\documentclass[12pt]{article}

\usepackage{bm, commath}
\usepackage{natbib}
\usepackage{caption}
\usepackage{graphicx}
\usepackage{amsmath, amsfonts, amsthm}
\usepackage{float}
\usepackage{booktabs,siunitx}
\usepackage{url}
\usepackage{mathabx}
\usepackage{multirow}
\usepackage{amssymb}
\usepackage{blkarray}
\usepackage{bbm}
\usepackage{multirow}

\usepackage{hyperref}
\usepackage{multicol}
\usepackage{algorithm}
\usepackage{authblk}
\usepackage[shortlabels]{enumitem}
\usepackage{threeparttable}
\usepackage{enumitem}

\usepackage{algpseudocode}
\usepackage{caption}

\makeatletter
\newenvironment{breakablealgorithm}
  {% \begin{breakablealgorithm}
   \par\noindent
   \refstepcounter{algorithm}
   \hrule height.8pt depth0pt \kern2pt
   \renewcommand{\caption}[2][\relax]{%
     {\raggedright\textbf{\ALG@name~\thealgorithm}. ##2\par}%
     \ifx\relax##1\relax
       \addcontentsline{loa}{algorithm}{\protect\numberline{\thealgorithm}##2}%
     \else
       \addcontentsline{loa}{algorithm}{\protect\numberline{\thealgorithm}##1}%
     \fi
     \kern2pt\hrule\kern2pt
   }}
  {% \end{breakablealgorithm}
   \kern2pt\hrule\relax
   \par
  }
\makeatother

\usepackage{listings}
\usepackage{bbm}
\usepackage{textcomp}
\usepackage{authblk}

\usepackage{sectsty}
\usepackage[doublespacing]{setspace}

\usepackage[utf8]{inputenc}
\usepackage{float}
\usepackage{tikz}
\usetikzlibrary{shapes,decorations,arrows,calc,arrows.meta,fit,positioning}

\usepackage[textsize=scriptsize, textwidth = 2cm, shadow]{todonotes}

\newcommand{\indep}{\mathrel{\perp\mspace{-10mu}\perp}}

\newtheorem{theorem}{Theorem}

\newtheorem{remark}{Remark}

\newtheorem{assumption}{Assumption}
\newtheorem*{assumption*}{Assumption}

\newtheorem{proposition}{Proposition}

\newtheorem{lemma}{Lemma}

\newtheorem{innercustomgeneric}{\customgenericname}
\providecommand{\customgenericname}{}
\newcommand{\newcustomtheorem}[2]{%
  \newenvironment{#1}[1]
  {%
   \renewcommand\customgenericname{#2}%
   \renewcommand\theinnercustomgeneric{##1}%
   \innercustomgeneric
  }
  {\endinnercustomgeneric}
}

\newcustomtheorem{customthm}{Theorem}
\newcustomtheorem{customassumption}{Assumption}

\usepackage{mathtools}

\usepackage{xcolor}



\allowdisplaybreaks

\begin{document}

\def\spacingset#1{\renewcommand{\baselinestretch}%
{#1}\small\normalsize} \spacingset{1}

\sectionfont{\bfseries\large\sffamily}%

\subsectionfont{\bfseries\sffamily\normalsize}%

% Identification and estimation of treatment effects under dynamic non-compliance with time-varying principal stratification

\title{Principal Treatment Effects With Time-Varying Nonadherence: Instrumented Hidden Markov Models for Survival Outcomes}

\author{Rui Wang$^1$, Kwun Chuen Gary Chan$^1$, Fei Gao$^{2,3}$\thanks{Email: {\tt fgao@fredhutch.org}}}

\affil{$^1$Department of Biostatistics, University of Washington, Seattle, Washington, USA\\
$^2$Vaccine and Infectious Disease Division, Fred Hutchinson Cancer Center, Seattle, Washington, USA\\
$^3$Public Health Sciences Division, Fred Hutchinson Cancer Center, Seattle, Washington, USA}
\date{}
\maketitle

\begin{abstract}
Noncompliance complicates the interpretation and estimation of randomized trials. The traditional intention-to-treat effect measures the effect of assignment rather than the effect of treatment uptake (the per-protocol effect). Under the point treatment setting, the complier average treatment effect has been proposed as an estimand for clinical trials with 	noncompliance. In this paper, we study time-varying noncompliance with a survival outcome under one-sided noncompliance. We propose the always-complier average treatment effect, defined as the per-protocol effect among the latent subgroup of participants who would adhere to their assigned treatment at every visit under either treatment assignment. We propose an instrumented hidden Markov model to describe the compliance trajectory and current-state event hazards, and establish nonparametric identification results under this model. We propose moment and parametric likelihood estimators and inverse-probability-weighted extensions for case-cohort and nested case-control sampling. We apply the proposed methodology to two HIV prevention studies, the Partners PrEP Study and the Preexposure Prophylaxis Initiative (iPrEx) study, to illustrate the methodology. 

\end{abstract}
\vspace{0.3 cm}

\noindent
\textsf{{\bf Keywords}: Case-cohort study; Hidden Markov model; Instrumental variable; Principal stratification; Nested case-control study; Noncompliance}

\newpage
\spacingset{1.6}

\setlength\abovedisplayskip{2pt}
\setlength\belowdisplayskip{1pt}%

\section{Introduction}

\subsection{Intercurrent events in clinical trials; Statistical methods for noncompliance}
Clinical trials have been regarded as the gold standard for causal inference. However, intercurrent events (ICEs) in clinical trials, which occur after treatment initiation, make the definition of the parameter of interest and estimation challenging \citep{FDA2021E9R1}. One of the common ICEs is noncompliance, which means the real treatment uptake may differ from treatment assignment. Therefore, even though the initial treatment assignment can be randomized, the causal relationship between the outcome of interest and the actual treatment uptake may be confounded by unmeasured variables. In the presence of noncompliance, the intention to treat (ITT) effect is the treatment effect of randomized treatment assignment rather than the actual treatment effect of treatment uptake \citep{angrist1996identification}, i.e., the per-protocol effect.

Estimating the treatment effects of actual treatment uptake with noncompliance can be challenging due to the potential unmeasured confounding.  In practice, people use the initial randomization as an instrumental variable (IV) to deal with noncompliance that is not time-varying \citep{angrist1996identification,hirano2000assessing}.  Moreover, IVs are commonly used for dealing with unmeasured confounding.  \citet{angrist1996identification}  studied instrumental variable methods under the potential outcomes framework. They showed that under an additional  monotonicity assumption, the average treatment effect among compliers can be identified and estimated by using the Wald ratio. The complier class is a latent subpopulation defined by the joint potential outcomes of treatment uptake, who always comply with the treatment assignment no matter which group they are being assigned to. The idea of defining causal estimands on meaningful latent subgroups is extended to other settings, and those latent subgroups are called principal strata \citep{frangakis2002principal}. In longitudinal trials, individuals may transition between compliance types over follow-up, while censoring and disease onset terminate subsequent adherence measurements. Standard instrumental-variable methods for point-treatment noncompliance do not simultaneously accommodate these dynamic compliance patterns and time-to-event outcomes.

In this paper, we study the problem of estimating treatment effects for a time-to-event outcome under a complex longitudinal noncompliance structure. We define the causal estimand on a subpopulation called always-compliers, which means they are compliers at every study visit. This definition of causal estimand follows the principal stratum strategies in the FDA guideline \citep{FDA2021E9R1}, that is, we aim to estimate the per-protocol effect on the principal stratum in which an intercurrent event would never occur. We propose a hidden Markov model (HMM) to model the compliance switching behavior and disease development pattern at each visit \citep{baum1970maximization,dai2012partially}. We also extend our framework to deal with two-stage sampling, including case-cohort sampling \citep{1986casecohort} and nested case-control sampling \citep{thomas1977addendum}.

\subsection{Motivating example: HIV prevention trials evaluating the efficacy of pre-exposure prophylaxis (PrEP)}
Human immunodeficiency virus (HIV) infection remains a major global public health challenge, with substantial morbidity and mortality worldwide \citep{fu2024global}. Antiretroviral medications have been widely evaluated and implemented as PrEP for HIV prevention, and multiple randomized clinical trials have demonstrated their efficacy. 
For example, the Partners PrEP Study, a randomized clinical trial conducted among serodiscordant heterosexual couples from Kenya and Uganda, reported a 75\% reduction in HIV incidence among participants assigned to combination tenofovir-emtricitabine (TDF–FTC) compared to placebo \citep{baeten2012antiretroviral}. In contrast, the Preexposure Prophylaxis Initiative (iPrEx) study, conducted among men who have sex with men,  reported a 44\% reduction in HIV incidence in the TDF–FTC group compared to the placebo group \citep{grant2010preexposure}. 
While these trials evaluated the same intervention, the substantial differences in estimated efficacy raise important questions about the role of adherence and its impact on trial results.

Noncompliance is a common challenge  in HIV prevention trials and is commonly assessed  using biomarkers  such as blood concentrations of PrEP medications. 
Evidence from both Partners PrEP and iPrEx suggests that noncompliance differs markedly between cases and controls and may substantially attenuate estimated treatment effects. 
In a case-cohort study nested within the Partners PrEP trial, \citet{donnell2014hiv} measured drug concentrations among all incident cases and a random sample of controls, finding that the overall compliance was 71\% among controls but only 21\% among cases. 
Similarly, in a nested case-control study within the iPrEx study, \citet{anderson2012emtricitabine} reported an even lower compliance rate among cases (8\% at the time of HIV detection), compared with $44\%$  among controls.
In both studies, longitudinal measurements of drug concentrations were available, providing rich information on adherence patterns over time. 
However, existing analyses have largely relied on cross-sectional or summary measures of compliance, leaving the role of time-varying noncompliance insufficiently explored. 
These data therefore offer a unique opportunity to better understand how longitudinal adherence dynamics influence HIV acquisition risk and observed trial-level efficacy, motivating the development of statistical methods that explicitly account for time-varying noncompliance.

\subsection{Related work}

Our work is related to the literature of adjusting for noncompliance using longitudinal data with initial randomization as an instrumental variable. One popular way to tackle this problem is to use structural nested models \citep{robins1997causal,vansteelandt2014structural}, which is a class of models that directly model the time-varying conditional treatment effects. The identification of the parameters in structural nested  models relies on the sequential ignorability assumption \citep{robins1986new} or instrumental variables \citep{robins1994correcting,hernan2006instruments}. In recent years, structural nested models with survival outcomes were developed for accounting for longitudinal noncompliance behavior in clinical trials. To name a few, \citet{ying2023structural} developed structural cumulative survival models and an estimating equation-based estimator. \citet{michiels2025adjusting} improved \citet{ying2023structural}'s estimation method by developing a doubly robust estimating equation. These methods target population-level treatment-regime effects under structural modeling assumptions, whereas our target is an event-risk ratio within a latent always-complier subgroup. 

The instrumental variable method can also be formulated in a  principal stratification framework \citep{frangakis2002principal}, which has been widely studied in point treatment settings \citep{angrist1996identification}. Instead of targeting the population averaged causal effects, the principal stratification framework focuses on the causal effect on a meaningful latent subgroup defined by the longitudinal noncompliance behavior and allows for heterogeneous effects across principal strata. \citet{angrist2024instrumental} defined various dynamic compliers groups and proposed estimation methods based on two-stage least squares in a longitudinal study with a continuous outcome. \citet{dai2012partially} developed a hidden Markov model for time-varying principal stratification and survival outcomes in HIV prevention trials. Their framework estimates intervention effects within principal strata whose behavior is unchanged by assignment, permitting a direct-effect interpretation. Building on this framework, we use initial randomization as an instrumental variable for treatment uptake under one-sided compliance. We establish identification of the causal effect among always-compliers while allowing time-varying transition probabilities and event hazards, and extend estimation to case-cohort and nested case-control sampling.

% \subsection{Our contribution}
% Our contributions for this paper are as follows:
% \begin{enumerate}
%     \item We formulate an instrumented HMM for time-varying compliance types and survival outcomes under one-sided uptake, targeting a causal risk ratio within the latent always-complier stratum.
%     \item We establish the formal identifiability results for HMM parameters, including initial probabilities, transition probabilities and emission probabilities. Our identifiability result remains valid for time-heterogeneous transition probabilities and emission probabilities.
%     \item We propose maximum likelihood and moment estimators for always-complier treatment effect. Furthermore, we extend our results to case-cohort study and nested case-control study.
% \end{enumerate}

% \subsection{Organization of this paper}
% Our paper is organized as follows. We will describe our methodology in section 2 and present our estimation methods in section 3. We describe extension of our method to case-cohort study and nested case-control in section 4. We present our simulation results in section 5. We reanalyzed the data from iPrEx study and partners PrEP study in section 6 and conclude the whole paper in section 7.

% REVIEW S16: Verify the latest Angrist working-paper version and dynamic complier definition; complete theorem-level comparisons with Dai, Ying and Michiels. Do not claim novelty from absence of a found precedent. Grant 2010 original abstract gives 44% (95% CI 15-63), PMID 21091279.

\section{Method}
\subsection{Set up}
Assume we have $n$ i.i.d. samples from true data generating distribution $P$. Let $Z_i$ indicate whether a subject $i$ ($i=1,...,n$) is assigned to the treatment arm ($Z_i = 1$) or the control arm ($Z_i=0$). After enrollment, participants are evaluated regularly at a series of discrete times, denoted as $t_k$, where $k \in\{ 1,...,K\}$. Let $A_{i,k}$ denote whether the treatment has been taken by the participant $i$ at visit $k$. Let $T_{i}$ denote the time of HIV diagnosis, $C_{i}$ denote the time of loss follow-up, let $Y_{i} = \min\{T_i,C_i\}$. Participant $i$ is followed up to time $Y_i$. Let $X_i$ be a set of baseline covariates. Our observed data for subject $i$ can be denoted as $(X_{i}, Z_i, A_{i,1},...,A_{i,Y_i},Y_i, \Delta_i)$, where $\Delta_i = I\{T_i\leq C_i\}$ is the indicator for event. For any time-varying variable $D$, let ${D}_{i,k_1:k_2}$ be $(D_{i, k_1},D_{i,k_1+1},...,D_{i,k_2})$.

{\color{black}
We adopt the potential-outcome framework \citep{rubin1974estimating} and suppress the participant index when no confusion arises. Let \(S_{1:K}=(S_1,\ldots,S_K)\) denote a participant’s latent compliance trajectory, where \(S_k\in\{\mathrm{CO},\mathrm{DE},\mathrm{AT},\mathrm{NT}\}\) represents the treatment-response type at visit \(k\). This entire trajectory is well defined before randomization, including at scheduled visits beyond the participant’s observed follow-up. Although compliance type may vary across visits, the trajectory is a pretreatment latent characteristic, which means treatment assignment determines which treatment response is realized, rather than determining the trajectory itself. States beyond follow-up are latent components of the model and do not represent treatment actually received after an event or death.

For assignment \(z\in\{0,1\}\), define the potential treatment trajectory by $A_k(Z=z)=g(z,S_k), k=1,\ldots,K,$ where $g(z,s)=z$ if $s=\mathrm{CO}$, $g(z,s)=1-z$ if $s=\mathrm{DE}$, $g(z,s)=1$ if  $s=\mathrm{AT}$, $g(z,s)=0$ if  $s=\mathrm{NT}$. Therefore, \(A_{1:K}(Z=z)\) is determined by \(z\) and \(S_{1:K}\). Observed treatment uptake agrees with \(A_k(Z)\) at visits at which uptake is observed.  

Let \(T(Z=z,A_{1:K} =a_{1:K})\) denote the potential event time under assignment \(z\) and treatment trajectory \(a_{1:K}\). We impose a no-anticipation condition: for every \(k\), any two plans \(a_{1:K}\) and \(\widetilde a_{1:K}\) satisfying \(a_{1:k}=\widetilde a_{1:k}\) satisfy $\mathbf{1}\{T(Z=z,A_{1:K} = a_{1:K})\le k\}
=
\mathbf{1}\{T(Z=z,A_{1:K} = \widetilde a_{1:K})\le k\}.$ That is, treatment decisions after visit \(k\) cannot affect whether the event has occurred by visit \(k\). Because this condition holds at every visit, it implies that if \(T(Z=z,A_{1:K} = a_{1:K})=k\), then $T(Z=z,A_{1:K} = \widetilde a_{1:K})=k
 \text{ whenever }
a_{1:k}=\widetilde a_{1:k}.$
Finally, define the potential event time under assignment alone as $T(Z=z)=T\bigl(Z=z,A_{1:K}=A_{1:K}(z)\bigr)$.  We can similarly define the potential outcomes of the censoring time $C$. } We will write $T(z),T(z,a_{1:K})$ as a shorthand of $T(Z=z),T(Z=z,A_{1:K} = a_{1:K})$ when no confusion arises. Similar notations can be defined for other variables.

\subsection{The causal estimand}
In the point treatment scenario, complier average treatment effect is usually the focus of identification and estimation \citep{angrist1996identification}. Similar to the point treatment case, in the longitudinal scenario we can define always-complier as the following latent population $\{S_{1} = \text{CO},...,S_{K} = \text{CO}\}$. The always-complier subgroup comprises those who always comply with treatment assignment at all visits, and {\color{black} is defined by the entire latent compliance trajectory, irrespective of the observed duration of follow-up; it does not require survival or observed adherence through visit $K$.} The average treatment effect among always-compliers (denoted as ACOATE) at time $k$ on the risk ratio scale is defined as
\begin{equation*}
    \text{ACOATE}(k) = \frac{1-P(T(Z=1,{A}_{1:K} = {1}_{1:K})>k|{S}_{1:K} = {\text{CO}_{1:K}})}{1-P(T(Z=0,{A}_{1:K} = {0}_{1:K})>k|{S}_{1:K} = {\text{CO}_{1:K}})}.
\end{equation*}

 Furthermore, among always-compliers, $T(Z=1,{A}_{1:K} ={1}_{1:K}) = T(Z=1)$, $T(Z=0,{A}_{1:K} = {0}_{1:K}) = T(Z=0)$ holds. Therefore, $\text{ACOATE}(k)$ can also be written as the following ITT effect among compliers:
\begin{align*}
     \text{ACOATE}(k) = \frac{1-P(T(Z=1)>k|{S}_{1:K} = {\text{CO}_{1:K}})}{1-P(T(Z=0)>k|{S}_{1:K} = {\text{CO}_{1:K}})},
\end{align*}
where the usual ITT effect is defined as
\begin{align*}
     \text{ITT}(k) = \frac{1-P(T(Z=1)>k)}{1-P(T(Z=0)>k)}.
\end{align*}
In summary, under the exclusion restriction, ACOATE can be interpreted both as a risk ratio comparing treatment assignments and as a risk ratio comparing actual treatment uptake within the latent always-complier stratum. It therefore provides a measure of treatment efficacy within a policy-relevant and clinically meaningful subgroup.

\begin{remark}
    Our definition of causal estimand corresponds to the principal stratum strategies, where the estimand is defined on the principal stratum in which an ICE would not occur \citep{FDA2021E9R1,deng2025inference}. The principal causal effects have been widely studied in causal inference literature but they have often been subject to scrutiny \citep{pearl2011principal,dawid2012imagine}. Identifying the subgroup of individuals that constitutes the principal stratum is also impossible without strong assumptions. However, the compliers still constitute a meaningful subpopulation. \citet{angrist2023instrumental} found that even though adherence rates and ITT estimates are different across different trials, the complier average treatment effect estimates are remarkably consistent.
\end{remark}

{\color{black}
\begin{remark}
    We can also define a class of estimands called the partial always-complier average treatment effect (PCOATE), given by
    \begin{align*}
    \mathrm{PCOATE}(k|k') = \frac{1-P(T(Z=1)>k|{S}_{1:k'} = {\mathrm{CO}_{1:k'}})}{1-P(T(Z=0)>k|{S}_{1:k'} = {\mathrm{CO}_{1:k'}})}, k \in \{1,2,...,K\}, k'\in \{0,1,...,K\},
\end{align*}
where we denote ${S}_{1:0} = \emptyset$. The endpoints satisfy $\mathrm{PCOATE}(k\mid0)=\mathrm{ITT}(k)$ and $\mathrm{PCOATE}(k\mid K)=\mathrm{ACOATE}(k)$, while intermediate values of the compliance-window length define assignment effects in different latent principal strata. Therefore, $\mathrm{PCOATE}(k\mid k'), k' = 1,...,K-1$ can be thought of as an interpolation between  $\mathrm{ACOATE}(k)$ and $\mathrm{ITT}(k)$.
\end{remark}
}

\subsection{Identification Assumptions}
In this section, we discuss assumptions that are needed to identify $\text{ACOATE}(t)$. 

\begin{assumption} [Consistency] If $Z=z$, then $T=T(z)$ and $C=C(z)$, and $A_k=A_k(z)$ at every visit at which uptake is observed. \label{assuumption: consistency}
\end{assumption}

The consistency assumption implies that (1) there is no interference between subjects; (2) there are no hidden treatment levels \citep{imbens2015causal}.

The second assumption is a standard assumption for instrumental variable methods:
\begin{assumption}[Standard instrumental variable assumptions]
The following conditions hold:
\begin{enumerate}[label=(\emph{\roman*}).]
    \item \textup{(Event exclusion restriction).} $T(0,a_{1:K})=T(1,a_{1:K})$ for every treatment plan. Write $T(a_{1:K})$ for this common event time. 
    %No exclusion restriction is imposed on censoring; arm-specific censoring is allowed subject to Assumption~\ref{Assumption: censoring}.
    \item\textup{(Strong monotonicity).} $A_{k}(Z=0)=0$ for $k = 1,...,K$.
    \item \textup{(IV independence).} The treatment assignment is independent of the potential outcome given the baseline covariates $X$:
    \begin{equation*}
        Z \indep ({S}_{1:K},T(Z=0),T(Z=1),C(Z=0),C(Z=1))|X
    \end{equation*}
\end{enumerate}
\label{assumption: IV}
\end{assumption}

    Assumption \ref{assumption: IV}(\romannumeral1) says after fixing the trajectory of treatment uptake, the initial randomization does not have effects on the outcome. Therefore, we can write $T(a_{1:K})$ as a shorthand of $T(z,a_{1:K})$.  Assumption \ref{assumption: IV}(\romannumeral2) says there are no defiers and always-takers. In other words, there is only one-sided compliance: participants who were randomized to the control group have no access to treatment. This assumption holds for both iPrEx and Partners PrEP trials since participants who were randomized to the control arm had no access to PrEP.  The strong monotonicity assumption under a point treatment setting was also made in \citet{ding2017principal}. We use $\mathcal{S} = \{CO,NT\}$ to denote the possible compliance type at one visit. According to our study design, \ref{assumption: IV}(\romannumeral3) holds without condition on $X$ since the treatment assignment is randomized.

We assume the following conditional independent censoring assumption, which is standard in survival analysis literature.
\begin{assumption}
   [Conditional independent censoring]
    We assume the potential outcomes of the censoring process are independent of the compliance type and the potential outcome of event $T$:
    \begin{equation*}
        (C(Z=0),C(Z=1))\indep ({S}_{1:K},T(Z=0),T(Z=1))|X.
\end{equation*}\label{Assumption: censoring}
\end{assumption}
Furthermore, we also need more structural assumptions to restrict the distribution of potential outcomes. The following assumption states that the time-varying principal strata satisfy a Markov property: the transition probabilities between adjacent visits do not depend on the history of compliance types, conditional on baseline covariates:
\begin{assumption}
    [Markov property of the transition probabilities of principal strata] $P(S_k = s_k|S_{k-1} = s_{k-1},...,S_1,X=x) = P(S_k = s_k|S_{k-1} = s_{k-1},X=x)$ for $s_k,s_{k-1} \in \{NT,CO\}$. \label{Assumption: Markov}
\end{assumption}

We denote by $q_{s_1,s_2,k}(x), s_1, s_2\in \mathcal{S} $ for the conditional transition probabilities from $s_1$ to $s_2$, from visit ${k-1}$ to visit $k$, where $k\in\{2,3,...,K\}$. We denote by $P(S_1=s|X)$,  as $p_{\text{NT}}(X)$, $p_{s}(X)$ for $s\in\mathcal{S}$. Those probabilities are called initial probabilities from standard HMM terminology.

\begin{assumption}
[Transient effect of principal strata on the hazard] The hazard of developing disease at visit $k$ only depends on the compliance type at visit $k$, given baseline covariates:
\begin{align*}
 &P(T(z) = k|T(z)\geq k,S_1=s_1,...,S_k=s_k ,...,S_{K}=s_{K},X=x) \\
 = &     P(T(z) = k|T(z)\geq k,S_k=s_k,X=x).
\end{align*}
   \label{Assumption: Transient effect}
\end{assumption}
This assumption says the hazard of developing disease at visit $k$ only depends on the compliance type at visit $k$, given baseline covariates.  We write $P(T(z) = k|T(z)\geq k,S_k=s,X=x) $ as $\lambda_{s,z,k}(X)$. 
%This assumption also restricts the possible values $\lambda_{s,z,k}(X)$ could take. For any given $k$ and $X$, $\lambda_{s,z,k}(X)$ can only take 3 values, which are $\lambda_{NT,z,k}(X)$, $\lambda_{CO,0,k}(X)$, $\lambda_{CO,1,k}(X)$. This is because the exclusion restriction assumption and Assumption \ref{Assumption: Transient effect}  imply $\lambda_{NT,z,k}(X)$ does not depend on $z$. To see this,
%\begin{align*}
%    &P(T(z=0) = t_k|T(z=0)\geq t_k,S_k=NT,X=x)\\
%    =&P(T(z=0) = t_k|T(z=0)\geq t_k,S_1=NT,...,S_k=NT ,...,S_{K}=NT,X=x)\\
   % =&P(T(z=0,\bar{0}) = t_k|T(z=0,\bar{0})\geq t_k,S_1=NT,...,S_k=NT ,...,S_{K}=NT,Z=0,X=x) \\
    %=&P(T(z=1,\bar{0}) = t_k|T(z=1,\bar{0})\geq t_k,S_1=NT,...,S_k=NT ,...,S_{K}=NT,Z=0,X=x)\\
    %=&P(T(z=1,\bar{0}) = t_k|T(z=1,\bar{0})\geq t_k,S_1=NT,...,S_k=NT ,...,S_{K}=NT,Z=1,X=x)\\
    %=&P(T(z=1) = t_k|T(z=1)\geq t_k,S_k=NT,X=x)
%\end{align*}
%Therefore, we will write $\lambda_{NT,k}(x)$ as a shorthand of  $\lambda_{NT,z,k}(x)$. 
In addition, we need the following positivity conditions:

% Since $\lambda(S_k,z,X)$ can only take three values, we denote $\lambda(S_k = NT,z,X)$, $\lambda(S_k = CO,0,X)$, $\lambda(S_k = CO,1,X)$ by  $\lambda_{1,k}(x)$, $\lambda_{2,k}(x)$, $\lambda_{3,k}(x)$ respectively.
{\color{black}
\begin{assumption}[Positivity]
\label{assump:positivity}
The following conditions hold: (i). The treatment assignment probabilities satisfy $0<P(Z=z\mid X=x)<1,
z\in\{0,1\}$; (ii). For every $k\in\{1,\ldots,K\}$, $s\in \mathcal{S}$ and $z\in\{0,1\}$, $P(T(z)\geq k|X)>0$, $P(C(z)\geq k|X)>0$,  $ P(S_k = s|T(z)\geq k,X)>0$; (iii).  For both $s\in\{\mathrm{CO},\mathrm{NT}\}$, the self-transition probability satisfies $P(S_k=s\mid S_{k-1}=s,X=x)>0$ for $k=2,\ldots,K$; (iv) $P(T(1)\geq k|T(1)\geq k-1,S_{k-1} = s,X)>0$ and $s\in \mathcal{S}$. (v). $P(T(0)\leq k|S_{1:K} = CO_{1:K})>0$ for $k = 1,...,K$.
\end{assumption}

Assumption~\ref{assump:positivity} ensures that the conditioning events and denominators in the identification argument have positive probability, at covariate values in the target support. Condition (i) gives assignment overlap. The condition $ P(S_k = s|T(z)\geq k,X)>0$ in condition (ii) is also useful for nonparametric identification for emission probabilities, see Lemma \ref{lemma: identification of parameters} (ii) below. Under consistency, IV independence, and independent censoring, condition (ii) also gives
\begin{align*}
&P(S_k=s,Y\geq k\mid Z=z,X=x)\\
=&P(S_k=s\mid T(z)\geq k,X=x)P(T(z)\geq k\mid X=x)\times P(C(z)\geq k\mid X=x)>0.
\end{align*}
Because event times start at visit 1, condition (ii) gives $p_s(x)>0$.  Together with the Markov assumption and condition (iii), this guarantees positive probability always-compliers. Condition (iv) gives positive survival probability to the next visit for each preceding state in the active arm. Condition (iv) and (ii) together implies
\begin{align*}
    &P(S_{k-1}=s,T(1)\ge k\mid X=x)
\\
 = &
P(T(1)\ge k
\mid S_{k-1}=s,T(1)\ge k-1,X=x)\\
&\times
P(S_{k-1}=s \mid T(1)\ge k-1, X=x)P( T(1)\ge k-1\mid X=x)>0,\\
\end{align*}
where the quantities $P(S_{k-1}=s,T(1)\ge k\mid X=x)$ is also useful for nonparametric identification for transition probabilities, see Lemma \ref{lemma: identification of parameters} (iii) below. Condition (v) makes the marginal control risk in the always-complier stratum positive. This is needed for defining causal estimand on the risk ratio scale, but not needed on the risk difference scale.

Let $G_{\mathrm{NT}}=\{S_{1:K}=\mathrm{NT}_{1:K}\}$.
On $G_{\mathrm{NT}}$, one-sided uptake gives
$A_{1:K}(0)=A_{1:K}(1)=0_{1:K}$, so event exclusion
implies $T(0)=T(1)$ on this stratum.
Assumptions~\ref{Assumption: Markov}
and~\ref{Assumption: Transient effect}, together with
Assumption~\ref{assump:positivity}(ii)--(iv), ensure
$P(G_{\mathrm{NT}},T(1)\geq k\mid X=x)>0$
for every $k\leq K$.
Since $T(0)=T(1)$ on $G_{\mathrm{NT}}$, the same
positivity holds under assignment 0.
Applying Assumption~\ref{Assumption: Transient effect}
on these positive conditioning events yields
\begin{align*}
\lambda_{\mathrm{NT},0,k}(x)
&=P(T(0)=k\mid T(0)\geq k,G_{\mathrm{NT}},X=x)\\
&=P(T(1)=k\mid T(1)\geq k,G_{\mathrm{NT}},X=x)=\lambda_{\mathrm{NT},1,k}(x).
\end{align*}
We henceforth write the shared hazard as
$\lambda_{\mathrm{NT},k}(x)$.

Under a complete randomization trial, the IV independence assumption may be simplified to $Z \indep ({S}_{1:K},T(0),T(1),C(0),C(1))$. However, other assumptions may not be justified without condition on $X$ even under complete randomization. For example, condition on the covariates makes the conditional independent censoring condition more plausible; the transition probability and emission probabilities may also vary with $X$.}

\subsection{Connections with classical HMMs}
Our model shares some similar properties as classical time-heterogeneous HMM. The classical HMM can be fully described by three sets of parameters, they are initial probabilities, transition probability and emission probabilities. The initial probabilities describe the probability of hidden status. In our case, the probabilities of being a never-taker or complier at the first visit serve as initial probabilities, they are $p_{NT}(x),p_{CO}(x)$. Transition probabilities in classical HMMs describe the conditional probabilities of hidden status given the hidden status in the previous stage. In our model, the counterpart of transition probability is the conditional probability of principal strata given the principal strata in the previous stage, that is, $q_{NT,NT,k}(x),q_{NT,CO,k}(x),q_{CO,NT,k}(x),q_{CO,CO,k}(x)$. Emission probabilities in classical HMM describe the conditional probability of observed outcome given the hidden status. In our model, the counterparts of emission probabilities are $\lambda_{NT,z,k}(X)$, $\lambda_{CO,0,k}(X)$, $\lambda_{CO,1,k}(X)$. Given the similarity between our model and the classical HMM, we will call corresponding parameters as initial probabilities, transition probabilities and emission probabilities, respectively.

Our model also shares some common properties with classical HMM. In classical HMM, conditional on hidden variable at time $t$, the random variable after time $t$ is independent of random variable before time $t$. Our model also has similar properties, which are described in Lemma \ref{lemma:lem_markov_property} below:

\begin{lemma}
\label{lemma:lem_markov_property}
Suppose Assumptions \ref{Assumption: Markov} and \ref{Assumption: Transient effect} hold. Fix $z\in\{0,1\}$ and $X=x$, and assume
that all conditioning events below have positive probability.

\begin{enumerate}
    \item For any $1 \le k_3 \le k-1 < k \le k_1 \le k_2 \le K$
    we have
    \begin{align*}
    &P\left(
    S_{k_1:k_2}=s_{k_1:k_2}
    \mid
    S_{k_3:k-1}=s_{k_3:k-1},
    T(z)\ge k,
    X=x
    \right) \\
     = &
    P\left(
    S_{k_1:k_2}=s_{k_1:k_2}
    \mid
    S_{k-1}=s_{k-1},
    T(z)\ge k,
    X=x
    \right) \\
  = &
    P\left(
    S_{k_1:k_2}=s_{k_1:k_2}
    \mid
    S_{k-1}=s_{k-1},
    X=x
    \right).
    \end{align*}

    \item For any $2\le k\le k_1\le K$ and $k\le k_2\le K$,
    \begin{align*}
    &P\left(
    S_{k:k_1}=s_{k:k_1},
    T(z)=k_2
    \mid
    S_{1:k-1}=s_{1:k-1},
    T(z)\ge k,
    X=x
    \right) \\
     = &
    P\left(
    S_{k:k_1}=s_{k:k_1},
    T(z)=k_2
    \mid
    S_{k-1}=s_{k-1},
    T(z)\ge k,
    X=x
    \right).
    \end{align*}
\end{enumerate}
\end{lemma}

Lemma~\ref{lemma:lem_markov_property}  shows that the proposed model retains a
conditional-independence structure analogous to that of a classical hidden
Markov model. In a standard HMM, conditional on the current hidden state,
the future hidden states are independent of the earlier hidden-state history.
Here, because follow-up is terminated by the event process, conditioning on
survival up to visit $k$ could in principle induce additional dependence
between past and future principal strata. Lemma~\ref{lemma:lem_markov_property}
shows that this additional conditioning does not
alter the Markov separation structure: conditional on $S_{k-1}$ and $X$,
the future principal-stratum process is independent of the earlier
principal-stratum history, even among individuals satisfying $T(z)\ge k$.
Moreover, the classical HMM has the separation property that conditional on the current hidden state, the past and future are independent, while part 2 of Lemma~\ref{lemma:lem_markov_property} shows that the joint distribution of future principal strata and a future
event time depends on the past principal strata only through $S_{k-1}$. Thus, our Hidden Markov model has a
structure closely resembling that of a classical HMM.

% \begin{assumption}
%     Either of the following three assumptions holds:
%     \begin{enumerate}
%         \item $P(S_{k+1}=NT|S_{k}=AT)=P(S_{k+1}=AT|S_{k}=NT) = 0$
%         \item $P(S_k = AT) = 0$, i.e., there is no always-takers.
%         \item The transition matrix doesn't depend on time.
%     \end{enumerate}
% \end{assumption}

% The first assumption says always takers and never takers can't transit to each others directly. The reason that this assumption might be plausible is that never-takers won't take the treatment under either treatment assignments, while always-takers will take the treatment under both treatment assignments, the assumption says such radical switch between those two status can't happen. The second assumption holds when participants have no access to the treatment outside the study. The third assumption says the principal strata is a time-homogeneous Markov chain.

\subsection{Identification results}

We now establish an identification result of ACOATE. The argument proceeds in
two steps. First, we show that the ACOATE can be written as a functional of the initial
probabilities, transition probabilities, and emission probabilities of the
proposed HMM. Second, we show that each of these model components is
identified from the observed data distribution under Assumptions \ref{assuumption: consistency}--\ref{assump:positivity}. {The key quantity in the definition of ACOATE is $P(T(z)>k|{S}_{1:K}={CO}_{1:K})$, which can be simplified as:
\begin{align*}
     &P(T(z)>k|{S}_{1:K}={CO}_{1:K})
    = \mathbbm{E}\Big[P(T(z)>k|{S}_{1:K}= {CO}_{1:K},X)\Big|{S}_{1:K} = {CO}_{1:K}\Big]\\ =&\mathbbm{E}\Bigg[P(T(z)>k|{S}_{1:K} = {CO}_{1:K},X)\frac{P({S}_{1:K} = {CO}_{1:K}|X)}{\mathbbm{E}[P({S}_{1:K} = {CO}_{1:K}|X)]}\Bigg]
\end{align*}
Therefore, for identification purposes we only need to prove that  $P({S}_{1:K} = {CO}_{1:K}|X)$ and $P(T(z)>k|{S}_{1:K} = {CO}_{1:K}, X)$ can be identified, where 
\begin{align*}
    P({S}_{1:K} = \mathrm{CO}_{1:K}\mid X)= p_{CO}(X)\prod_{k=2}^Kq_{CO,CO,k}(X),
\end{align*}
Hence, it's a function of initial and transition probabilities. Furthermore, $P(T(z)>k|{S}_{1:K} = {CO}_{1:K}, X)$ can be written as 
{\small
\begin{align*}
    & P(T(z)>k|{S}_{1:K} ={CO}_{1:K}, X)\\
    = & P(T(z)> 1|{S}_{1:K}={CO}_{1:K},X)\frac{P(T(z)> 2|{S}_{1:K}={CO}_{1:K},X)}{P(T(z)> 1|{S}_{1:K}={CO}_{1:K},X)} \times \cdots \times\frac{P(T(z)> k|{S}_{1:K}={CO}_{1:K},X)}{P(T(z)> {k-1}|{S}_{1:K}={CO}_{1:K},X)} \\
    = & \prod_{ k' = 1}^k \Big(1-z\lambda_{CO,1,k'}(X)-(1-z)\lambda_{CO,0,k'}(X)\Big).
\end{align*}}
Hence it is a functional of emission probabilities. To sum up, $\text{ACOATE}(t)$ can be identified as long as we can identify the HMM parameters, i.e., $\{p_s(x),s \in \mathcal{S}\}$, $\{q_{s,s',k}(x),s,s'\in \mathcal{S}, k \in \{2,3,...,K\}\}$ and $\{\lambda_{s,z,k}(x), s \in \mathcal{S}, z \in \{0,1\},k \in \{1,2,...,K\}\}$. The next lemma states that, the HMM parameters can be identified through a sequence of linear equations.}

\begin{lemma}
    Under Assumptions 1 to 6, initial probabilities  $\{p_s(x),s \in \mathcal{S}\}$, transition probabilities $\{q_{s,s',k}(x),s,s'\in \mathcal{S}, k \in \{2,3,...,K\}\}$ and emission probabilities $\{\lambda_{s,z,k}(x), s \in \mathcal{S}, z \in \{0,1\},k \in \{1,2,...,K\}\}$ can be identified. The identification formulas are given below.
    \begin{enumerate}[label=(\emph{\roman*}).]
        \item The initial probabilities can be identified through solving the following linear equations:
        \begin{align*}
            P(A_1=0|Z=1,X)= p_{NT}(X), p_{NT}(X)+p_{CO}(X)=1
        \end{align*}
        \item The emission probabilities can be identified through solving the following linear equations:
        \begin{align*}
            &P(T=k|A_k=0,Z=1,Y\geq k,X) = \lambda_{NT,k}(X),\\
            &P(T=k|A_k=1,Z=1,Y\geq k,X) = \lambda_{CO,1,k}(X),\\
            &P(T=k|A_k=0,Z=0,Y\geq k,X) \\
            = & \lambda_{CO,0,k}(X)P(S_k=CO|T(0)\geq k,X)+\lambda_{NT,k}(X)P(S_k=NT|T(0)\geq k,X)
        \end{align*}
        Define $\pi^{(z)}_{s,k}(x)=P(S_k=s\mid T(z)\geq k,X=x)$. Starting with $\pi^{(z)}_{s,1}(x)=p_s(x)$, the survivor mixture is computed for $k\geq2$ as
        \[
        \pi^{(z)}_{s,k}(x)=
        \frac{\sum_{r\in\mathcal S}\pi^{(z)}_{r,k-1}(x)\{1-\lambda_{r,z,k-1}(x)\}q_{r,s,k}(x)}
        {\sum_{r\in\mathcal S}\pi^{(z)}_{r,k-1}(x)\{1-\lambda_{r,z,k-1}(x)\}}.
        \]
        The mixture at visit $k$ uses transitions at $k$ and event hazards through $k-1$. With $h_{0,k}(x)=P(T=k\mid Z=0,Y\geq k,X=x)$, the control CO hazard is identified by
        \[
        \lambda_{\mathrm{CO},0,k}(x)=
        \frac{h_{0,k}(x)-\pi^{(0)}_{\mathrm{NT},k}(x)\lambda_{\mathrm{NT},k}(x)}{\pi^{(0)}_{\mathrm{CO},k}(x)}.
        \]
        \item The transition probabilities at time $k$ can be solved through the following linear equations:
        \begin{align*}
    &q_{NT,NT,k}(X) = P(A_k = 0\vert A_{k-1}=0,Z=1,Y\geq k,X),\\
    &q_{CO,CO,k}(X) = P(A_k = 1\vert A_{k-1}=1,Z=1,Y\geq k,X),\\
    &q_{NT,NT,k}(X)+q_{NT,CO,k}(X)=1,\\
    &q_{CO,NT,k}(X)+q_{CO,CO,k}(X)=1.
        \end{align*}
    \end{enumerate}
    \label{lemma: identification of parameters}
\end{lemma}

Identification proceeds by induction: identify $p_s$ and the visit-1 hazards, then at each $k\geq2$ identify $q_{r,s,k}$ from the active arm, update the control survivor mixture using hazards through $k-1$, and solve for $\lambda_{\mathrm{CO},0,k}$. Note that Lemma \ref{lemma: identification of parameters} implies that the parameters for HMM can be solved via linear equations.  As a conclusion, we have the following result:

\begin{theorem}
    Under Assumptions 1 to 6, $\text{ACOATE}(k)$ can be identified for $k \in \{1,...,K\}$.
\end{theorem}

\begin{remark}
    Similarly, the $PCOATE$ estimands can also be written as a function of HMM parameters, and therefore they are identifiable. Please see Supplemental Material \ref{sec: Partial complier estimands} for more information.
\end{remark}

\subsection{Characterizing covariate distribution for always-compliers}
Although we generally cannot identify which individuals are always-compliers, we can identify the covariate distribution within this group.

\begin{proposition}[Identification of covariate functionals among always-compliers]
\label{prop:aco_covariates}
 Under Assumptions~1--6, for any
function $g$ satisfying $\mathbbm{E}[|g(X)|]<\infty$, the functional
$\mathbbm{E}[g(X)\mid{S}_{1:K} = {CO}_{1:K}]$ is identified by
\[
\mathbbm{E}[g(X)\mid{S}_{1:K} = {CO}_{1:K}]
=
\frac{
\mathbbm{E}\left[
g(X)p_{\mathrm{CO}}(X)
\prod_{k=2}^{K}q_{\mathrm{CO},\mathrm{CO},k}(X)
\right]
}{
\mathbbm{E}\left[
p_{\mathrm{CO}}(X)
\prod_{k=2}^{K}q_{\mathrm{CO},\mathrm{CO},k}(X)
\right]
}.
\]
In particular, define the observed-data functional
\[
r(x)
=
P(A_1=1\mid Z=1,X=x)
\prod_{k=2}^{K}
P(A_k=1\mid A_{k-1}=1,Z=1,Y\geq k,X=x).
\]
Then
\[
\mathbbm{E}[g(X)\mid{S}_{1:K} = {CO}_{1:K}]
=
\frac{\int g(x)r(x)\,dF_X(x)}
     {\int r(x)\,dF_X(x)}.
\]
\end{proposition}

By taking $g$ to be the identity function in Proposition \ref{prop:aco_covariates}, we can identify the mean covariate vector among always-compliers and thus characterize their covariate profile. The covariate profiles of partial compliers can be identified similarly; see Section \ref{subsec:Identifying covariate distribution} of the Supplemental Material for a more general result. Related results on identifying the distribution of observed covariates within latent principal strata appear elsewhere in the IV literature; see, for example, \citet{ABADIE2003231}.

\section{Estimation and Inference}
\subsection{Moment estimator (ME)}
Our first estimator is a moment estimator based on the identification formula in Lemma \ref{lemma: identification of parameters}. We can replace all population quantities in Lemma \ref{lemma: identification of parameters} with their empirical counterparts, then we can solve for the parameters $\widehat{p}_j(X),\widehat{q}_{ij,k}(X),\widehat{\lambda}_{i,z,k}(X)$. When there are no baseline covariates, the population quantities in Lemma \ref{lemma: identification of parameters} can be estimated nonparametrically. When there are baseline covariates, we can specify parametric models for each nuisance model, for example, we can specify logistic regression models for $P(A_1=1\mid Z=1,X)$, $P(A_{k+1}=1\mid Z=1,A_k=a_k,Y\geq k+1,X)$ and $P(T=k\mid A_k=a_k,Z=z,Y\geq k,X)$ for supported values of $(a_k,z)$. Models for initial probabilities and transition probabilities
use active-arm uptake. Transition probabilities are
fitted among participants with $Y\geq k+1$. Control-arm uptake is
identically zero and provides no information about
these parameters, whereas control-arm event data
identify the control complier hazard through the
survivor-mixture equation.  By Lemma \ref{lemma: identification of parameters}, we can solve for $\widehat{p}_i(X),\widehat{q}_{ij,k}(X),\widehat{\lambda}_{k}(X)$ recursively. Then $P(T(z)>k|{S}_{1:K}={CO}_{1:K})$ can be estimated by the following plug-in estimator:
\begin{align*}
&\widehat{P}(T(z)>k|{S}_{1:K}={CO}_{1:K})\\
=&\frac{1}{n}\sum_{i=1}^n\Bigg[\widehat{P}(T(z)>k|{S}_{1:K} = {CO}_{1:K},X_i)\widehat{P}({S}_{1:K} = {CO}_{1:K}|X_i)\Bigg]/\frac{1}{n}\sum_{i=1}^n[\widehat{P}({S}_{1:K} = {CO}_{1:K}|X_i)]
\end{align*}
where
\begin{align*}
    &\widehat{P}(T(z)>k|{S}_{1:K} = {CO}_{1:K},X_i) = \prod_{ k' = 1}^k \Big(1-z\widehat{\lambda}_{CO,1,k'}(X_i)-(1-z)\widehat{\lambda}_{CO,0,k'}(X_i)\Big),\\
    &\widehat{P}({S}_{1:K} = {CO}_{1:K}|X_i) = \widehat{p}_{CO}(X_i)\prod_{k=2}^K\widehat{q}_{CO,CO,k}(X_i).
\end{align*}
Then $\text{ACOATE}(k)$ can be estimated by
\begin{align*}
    \widehat{\text{ACOATE}}(k) = \frac{1-\widehat{P}(T(1)>k|{S}_{1:K}={CO}_{1:K})}{1-\widehat{P}(T(0)>k|{S}_{1:K}={CO}_{1:K})}.
\end{align*}

The standard error estimates and confidence intervals can be obtained via bootstrap.

\subsection{Maximum likelihood estimator (MLE)}
Moment estimation requires nuisance models for observable conditional probabilities that map to HMM parameters through Lemma \ref{lemma: identification of parameters}. A likelihood approach instead models the HMM parameters: initial probabilities, transitions, and hazards, directly and can pool information across visits under time-homogeneous or shared-parameter restrictions. Moreover, MLE would be at least as efficient as the moment estimator under correct parametric model specification.

{\color{black}
Now we derive the likelihood function in terms of the HMM parameters. 
Define the compatibility indicator $c_{ik}(s)
=
I\left\{
A_{i,k}=Z_i I(s=\mathrm{CO})
\right\}.$ Also define $D_{i,k}
=
I(k=Y_i,\Delta_i=1),$ so that $D_{ik}=1$ only when visit $k$ is the terminal visit and the
event is observed. Define the visit-specific observed-data contribution
given state $s$ by
\begin{equation*}
g_{ik}(s)
=
c_{ik}(s)
\lambda_{s,Z_i,k}(X_i)^{D_{ik}}
\{1-\lambda_{s,Z_i,k}(X_i)\}^{1-D_{ik}}.
\end{equation*}
Equivalently,
\[
g_{ik}(s)
=
\begin{cases}
c_{ik}(s)\{1-\lambda_{s,Z_i,k}(X_i)\},
& k<Y_i,\\[1mm]
c_{ik}(s)\lambda_{s,Z_i,Y_i}(X_i),
& k=Y_i,\ \Delta_i=1,\\[1mm]
c_{ik}(s)\{1-\lambda_{s,Z_i,Y_i}(X_i)\},
& k=Y_i,\ \Delta_i=0.
\end{cases}
\]

Under conditional independent censoring, factors involving only the
censoring distribution can be omitted from the likelihood for the HMM
parameters. Hence, up to a multiplicative factor not depending on the
latent-state trajectory, the complete-data likelihood contribution for
subject $i$ and latent trajectory
$s_{1:Y_i}=(s_1,\ldots,s_{Y_i})$ is
\begin{equation*}
\ell_i(s_{1:Y_i};\theta)
=
p_{s_1}(X_i)
g_{i1}(s_1)
\prod_{k=2}^{Y_i}
q_{s_{k-1}s_k,k}(X_i)
g_{ik}(s_k).
\end{equation*}
Therefore, the observed-data likelihood contribution of subject $i$ is $L_i(\theta)
=
\sum_{s_{1:Y_i}\in\mathcal{S}^{Y_i}}
\ell_i(s_{1:Y_i};\theta).$

 We can specify parametric models for ${p}_s(X),{q}_{s_1,s_2,k}(X),{\lambda}_{s,z,k}(X)$. By maximizing this likelihood, we can also obtain estimates for $\widehat{p}_s(X),\widehat{q}_{s_1,s_2,k}(X),\widehat{\lambda}_{s,z,k}(X)$. Then we can similarly use the plug-in estimator as the moment estimator for estimating $\text{ACOATE}(t)$. 

For the implementation presented here, we parameterize the HMM using generalized linear models and impose time homogeneity: $q_{s_1,s_2,k}(X)$ and $\lambda_{s,z,k}(X)$ do not depend on $k$. Identification itself allows visit-specific transitions and hazards.  We model the probability of being
a complier at the first visit by the following generalized linear models:
\begin{align*}
& p_{\mathrm{CO}}(X_i;\theta_p)
=
P(S_{i1}=\mathrm{CO}\mid X_i)
=
\operatorname{expit}(X_i^\top\theta_p),\\
& q_{\mathrm{NT},\mathrm{CO},k}(X_i;\theta_{q,\mathrm{NT}}) = \operatorname{expit}(X_i^\top\theta_{q,\mathrm{NT}}), \\
&q_{\mathrm{CO},\mathrm{CO},k}(X_i;\theta_{q,\mathrm{CO}})
=
\operatorname{expit}(X_i^\top\theta_{q,\mathrm{CO}}),\\
&\lambda_{s,z,k}(X_i;\theta_{\lambda,s,z})
=
\operatorname{expit}(X_i^\top\theta_{\lambda,s,z}), s \in \mathcal{S}, z\in \{0,1\}.
\end{align*}
Here $X_i$ includes an intercept. The identifying model requires $\theta_{\lambda,\mathrm{NT},0}=\theta_{\lambda,\mathrm{NT},1}=\theta_{\lambda,\mathrm{NT}}$; NT contributions from both arms are pooled. The application additionally equates CO covariate slopes across arms while allowing separate intercepts. This latter restriction is a modeling choice rather than a part of the general identification result.

We describe an EM algorithm for solving the maximization problem efficiently in Algorithm \ref{alg:acoate_em}.  }

\begin{breakablealgorithm}
\caption{Time-homogeneous EM estimation of ACOATE (weighted pseudo-likelihood for phase-II samples)}
\label{alg:acoate_em}
\footnotesize

\noindent
\textbf{Input:}
Observed data $O_i=(Z_i,A_{1,i},\ldots,A_{Y_i,i},Y_i,\Delta_i,X_i),i=1,\ldots,n$;
initial parameter values $\theta^{(0)}
=
(
\theta_p^{(0)}$,$
\theta_{q,\mathrm{NT}}^{(0)}$, $
\theta_{q,\mathrm{CO}}^{(0)}$, $
\theta_\lambda^{(0)}
)$, where
$\theta_\lambda=(\theta_{\lambda,\mathrm{NT}},\theta_{\lambda,\mathrm{CO},0},\theta_{\lambda,\mathrm{CO},1})$, with $\theta_{\lambda,\mathrm{NT},z}=\theta_{\lambda,\mathrm{NT}}$,
and pre-estimated weights \(w_i\). For \(s\in\mathcal S\), let $\lambda_{ik}^{(m)}(s)
:=
\lambda_{s,Z_i,k}(X_i;\theta_{\lambda,s,Z_i}^{(m)})
=
P\{T(Z_i)=k
\mid
S_k=s,T(Z_i)\geq k,X_i;
\theta^{(m)}
\},$ $r_{ik} = 1\{k<Y_i, \text{ or } (k = Y_i,\Delta_i = 0)\}$. The observed-data contribution at visit \(j\), conditional on \(S_j=s\),
is therefore $$e_{ik}^{(m)}(s)
=
c_{ik}(s)
\left\{\lambda_{ik}^{(m)}(s)\right\}^{D_{ik}}
\left\{1-\lambda_{ik}^{(m)}(s)\right\}^{r_{ik}}.$$

\vspace{0.5em}
\noindent
\textbf{Step I: E-step.}
At iteration \(m\), compute the posterior probabilities of the latent states
and latent-state transitions under \(\theta^{(m)}\).

\begin{enumerate}

\item
For each subject \(i\), calculate the initial probabilities $\pi_i^{(m)}(s)
:=
P(S_1=s\mid X_i;\theta^{(m)}),
s\in\mathcal S,$ and the transition probabilities $q_{ij}^{(m)}(r,s)
:=
P(S_j=s\mid S_{j-1}=r,X_i;\theta^{(m)}),
r,s\in\mathcal S, j=2,\ldots,Y_i.$

\item
\textit{Forward algorithm.}
Define $\alpha_{i1}^{(m)}(s)
=
\pi_i^{(m)}(s)e_{i1}^{(m)}(s),
 s\in\mathcal S.$ For \(j=2,\ldots,Y_i\), recursively calculate
\[
\alpha_{ij}^{(m)}(s)
=
e_{ij}^{(m)}(s)
\sum_{r\in\mathcal S}
\alpha_{i,j-1}^{(m)}(r)
q_{ij}^{(m)}(r,s).
\]

\item
\textit{Backward algorithm.}
Initialize $\beta_{iY_i}^{(m)}(s)=1,
 s\in\mathcal S.$ For \(j=Y_i,Y_i-1,\ldots,2\), recursively calculate
\[
\beta_{i,j-1}^{(m)}(r)
=
\sum_{s\in\mathcal S}
q_{ij}^{(m)}(r,s)
e_{ij}^{(m)}(s)
\beta_{ij}^{(m)}(s),
 r\in\mathcal S.
\]

\item
Compute the posterior state probabilities
\[
\gamma_{ij}^{(m)}(s)
=
P(S_j=s\mid O_i;\theta^{(m)})
=
\frac{
\alpha_{ij}^{(m)}(s)\beta_{ij}^{(m)}(s)
}{
\sum_{u\in\mathcal S}
\alpha_{ij}^{(m)}(u)\beta_{ij}^{(m)}(u)
}.
\]
For \(j=2,\ldots,Y_i\), compute the posterior transition probabilities
\begin{align*}
\xi_{ij}^{(m)}(r,s)
&=
P(S_{j-1}=r,S_j=s\mid O_i;\theta^{(m)})=
\frac{
\alpha_{i,j-1}^{(m)}(r)
q_{ij}^{(m)}(r,s)
e_{ij}^{(m)}(s)
\beta_{ij}^{(m)}(s)
}{
\displaystyle
\sum_{u,v\in\mathcal S}
\alpha_{i,j-1}^{(m)}(u)
q_{ij}^{(m)}(u,v)
e_{ij}^{(m)}(v)
\beta_{ij}^{(m)}(v)
}.
\end{align*}

\end{enumerate}

\vspace{0.5em}
\noindent
\textbf{Step II: M-step.}
Update the model parameters using the posterior probabilities obtained in
the E-step.

\begin{enumerate}

\item
\textit{Initial probability model.}
Update \(\theta_p^{(m+1)}\) by solving the following weighted estimating equation:
\[
\sum_{i=1}^n
w_i
\left\{
\gamma_{i1}^{(m)}(\mathrm{CO})
-
p_{\mathrm{CO}}(X_i;\theta_p)
\right\}
X_i
=
0.
\]
For a logistic model, this can be implemented as a weighted logistic
regression with fractional response
\(\gamma_{i1}^{(m)}(\mathrm{CO})\).
Denote the resulting estimate by
\(\theta_p^{(m+1)}\).

\item
\textit{Transition models.}
Update \(\theta_{q,\mathrm{NT}}^{(m+1)}\) by solving
\begin{align*}
0
=
\sum_{i=1}^n w_i
\sum_{k=2}^{Y_i}
X_i
\Big[
&
\xi_{ik}^{(m)}(\mathrm{NT},\mathrm{CO})
\{1-q_{\mathrm{NT},\mathrm{CO},k}(X_i;\theta_{q,\mathrm{NT}})\}
-
\xi_{ik}^{(m)}(\mathrm{NT},\mathrm{NT})
q_{\mathrm{NT},\mathrm{CO},k}(X_i;\theta_{q,\mathrm{NT}})
\Big],
\end{align*}
and update \(\theta_{q,\mathrm{CO}}^{(m+1)}\) by solving
\begin{align*}
0
=
\sum_{i=1}^n w_i
\sum_{k=2}^{Y_i}
X_i
\Big[
&
\xi_{ik}^{(m)}(\mathrm{CO},\mathrm{CO})
\{1-q_{\mathrm{CO},\mathrm{CO},k}(X_i;\theta_{q,\mathrm{CO}})\}
-
\xi_{ik}^{(m)}(\mathrm{CO},\mathrm{NT})
q_{\mathrm{CO},\mathrm{CO},k}(X_i;\theta_{q,\mathrm{CO}})
\Big].
\end{align*}
Denote the resulting estimates by
$\theta_{q,\mathrm{NT}}^{(m+1)}$ and $\theta_{q,\mathrm{CO}}^{(m+1)}$.

\item
\textit{Emission models.}
Update the emission parameters by maximizing the expected
complete-data log-likelihood
\begin{align*}
Q_{\mathrm{emission}}(\theta_\lambda)
=
\sum_{i=1}^n w_i
\sum_{k=1}^{Y_i}
\sum_{s\in\mathcal S}
\gamma_{ik}^{(m)}(s)
\Big[
&
D_{ik}
\log\lambda_{s,Z_i,k}(X_i;\theta_{\lambda,s,Z_i})
+
r_{ik}
\log(1-\lambda_{s,Z_i,k}(X_i;\theta_{\lambda,s,Z_i}))
\Big],
\end{align*}
subject to $\theta_{\lambda,\mathrm{NT},0}=\theta_{\lambda,\mathrm{NT},1}$. Pool NT contributions from both arms in this maximization; impose equal CO slopes only if that additional model is specified. Denote the update by $\theta_\lambda^{(m+1)}$.

\end{enumerate}

Repeat Steps I and II until convergence. Let
\(\widehat{\theta}\) denote the resulting maximum likelihood estimate.

\vspace{0.5em}
\noindent
\textbf{Step III: Estimation of the ACOATE.}

For \(z\in\{0,1\}\), estimate the conditional survival probability among
subjects whose latent state remains \(\mathrm{CO}\) at all \(K\) visits by
\[
\widehat{P}
\left\{
T(z)>k
\mid
S_{1:K}=\mathrm{CO}_{1:K},X_i
\right\}
=
\prod_{k'=1}^{k}
\left[
1-
(1-z)\lambda_{\mathrm{CO},0,k'}(X_i;\widehat{\theta}_{\lambda,\mathrm{CO},0})
-
z\lambda_{\mathrm{CO},1,k'}(X_i;\widehat{\theta}_{\lambda,\mathrm{CO},1})
\right].
\]
The probability of belonging to the always-\(\mathrm{CO}\) principal
stratum is estimated by
\[
\widehat{P}
\left(
S_{1:K}=\mathrm{CO}_{1:K}
\mid X_i
\right)
=
p_{\mathrm{CO}}(X_i;\widehat{\theta}_p)
\prod_{k=2}^{K}
q_{\mathrm{CO},\mathrm{CO},k}(X_i;\widehat{\theta}_{q,\mathrm{CO}}).
\]
Therefore,
\begin{align*}
&
\widehat{P}
\left(
T(z)>k
\mid
S_{1:K}=\mathrm{CO}_{1:K}
\right) =
\frac{
\displaystyle
\sum_{i=1}^n
\widehat{P}
\left\{
T(z)>k
\mid
S_{1:K}=\mathrm{CO}_{1:K},X_i
\right\}
\widehat{P}
\left(
S_{1:K}=\mathrm{CO}_{1:K}
\mid X_i
\right)
}{
\displaystyle
\sum_{i=1}^n
\widehat{P}
\left(
S_{1:K}=\mathrm{CO}_{1:K}
\mid X_i
\right)
}.
\end{align*}
Finally, estimate the ACOATE at time \(k\) by
\[
\widehat{\mathrm{ACOATE}}(k)
=
\frac{
1-
\widehat{P}
(
T(1)>k
\mid
S_{1:K}=\mathrm{CO}_{1:K}
)
}{
1-
\widehat{P}
(
T(0)>k
\mid
S_{1:K}=\mathrm{CO}_{1:K}
)
}.
\]

\end{breakablealgorithm}

\section{Extensions to case-cohort study and nested case-control study}

In this section, we consider two commonly used study designs in epidemiology, case-cohort design and nested case-control design, which involve second-stage sampling from a cohort. Let $R_i\in \{0,1\}$ be the sampling indicator for participant $i$. Let $\mathcal{H}$ denote the full cohort data, defined as
\begin{align*}
    \mathcal{H} = \{\mathcal{H}_i = (X_i,Y_i, Z_i, \Delta_i, A_{i,k};1 \leq k\leq Y_i); i = 1,..., n\},
\end{align*}
where $\mathcal{H}_i$ represents the complete cohort data for individual $i$. Similarly, we can define the skeleton of full cohort:
\begin{align*}
    \mathcal{F} = \{\mathcal{F}_i = (X_i,Y_i, Z_i, \Delta_i;1 \leq k\leq Y_i); i = 1,..., n\},
\end{align*}
where $\mathcal{F}_i$ is the skeleton of full cohort data for individual $i$. The skeleton of full cohort data $\mathcal{F}$ contains everything in $\mathcal{H}$ but not the longitudinal measure of biomarkers. We assume for both case-cohort design and nested case-control design we consider, $\mathcal{F}$ is observed, $\mathcal{H}_i$ is only fully observed for those with $R_i = 1$.

\subsection{Case-cohort design}

Case-cohort design is a popular two-stage sampling design introduced by \citet{1986casecohort}. We first describe a Bernoulli two-phase design: all cases are included and each noncase is independently sampled with probability \(\pi\).   Therefore, the conditional probability of being sampled, given the skeleton of the full-cohort data, is $P(R_i=1\mid\mathcal{H}) = P(R_i=1\mid\mathcal{F})
=
P(R_i=1\mid\Delta_i)
=
\Delta_i+(1-\Delta_i)\pi.$ To account for the sampling design, each participant can be weighted by the inverse of their sampling probability. Specifically, we use the inverse probability weight $w_i
=
\frac{R_i}{P(R_i=1\mid\Delta_i)}
=
\frac{R_i}{\Delta_i+(1-\Delta_i)\pi}.$ To see why simple inverse probability weighting (IPW) works here, let $g$ be any moment function such that $\mathbb{E}[g(\mathcal{H}_i)]=0$, then
\begin{align*}
    \mathbb{E}\left[\frac{R_i}{P(R=1|\Delta_i)}g(\mathcal{H}_i)\right]=\mathbb{E}\left[\frac{R_i}{P(R=1|\mathcal{H}_i)}g(\mathcal{H}_i)\right]=\mathbb{E}\left[g(\mathcal{H}_i)\right]=0.
\end{align*}
Therefore the IPW approach can be applied to both moment estimator and maximum likelihood estimator since both of them can be viewed as estimating equation estimators. Therefore, to account for case-cohort design, we need to weight each subject $i$ with $R_i/{P}(R=1|\Delta_i)$, then we perform the moment estimator or maximum likelihood estimator as we mentioned before. The standard error estimates and confidence intervals can be obtained through bootstrap.

\subsection{Nested case-control design}\label{sec:ncc}
We consider another popular cohort-based sampling method called nested case-control sampling method \citep{liddell1977methods} in this section. For nested case-control (NCC) design, all cases are included and \(m\) controls are sampled from each case's risk set. Let $\mathcal{R}_i = \{j:1\leq j \leq n, Y_j \geq Y_i, j \neq i\}$ be the risk set of $Y_i$ excluding $i$.  
Then at each event time $Y_i$, $m$ samples from $\mathcal{R}_i$ are obtained without replacement as control. Let $R_{0ij}$ be a binary random variable with $R_{0ij}=1$ indicating subject $j$ being selected as control for subject $i$. Let $R_{i}$ be a binary indicator with $R_{i}=1$ being sampled into nested case-control dataset, then $R_{j} = \Delta_j+(1-\Delta_j)R_{0j}$, where $R_{0j} = 1-\prod_{i:j\in\mathcal{R}_i}(1-\Delta_iR_{0ij})$.

% $N_i = \#\mathcal{R}_i$, where $\mathcal{R}_i$ is the at risk set. For each $Y_i$ with $\Delta_i = 1$, we sample without replacement a set $\tilde{\mathcal{R}}_{i0} = \{j_{i1},...,j_{im}\}$ of individuals, where $m<Y_i$, from $\mathcal{R}_i\backslash \{i\}$. Let $\tilde{\mathcal{R}}_i = \tilde{\mathcal{R}}_{i0} \cup \{i\}$
% Assume that the covariate values up to $A_j(Y_i)$ are obtained when $j \in \tilde{\mathcal{R}}_i$.

The probability that individual $j$ is ever selected as a control in the nested case-control study, conditional on $\mathcal{F}$, is given by \citep{samuelsen1997psudolikelihood}
\begin{equation*}
    p_{0j}
    =
    1-\prod_{i:j\in \mathcal{R}_i}
    \left(
    1-\frac{m}{\lvert \mathcal{R}_i\rvert}\Delta_i
    \right),
\end{equation*}
where $\lvert\mathcal{R}_i\rvert$ denotes the cardinality of the risk set $\mathcal{R}_i$. To see this, when $j\in \mathcal{R}_i$, subject $j$ belongs to the risk set for case $i$, and the conditional probability that subject $j$ is selected as a control at time $Y_i$ is $\frac{m}{\lvert\mathcal{R}_i\rvert}\Delta_i.$ Since the control samples drawn at distinct event times are conditionally independent given $\mathcal{F}$, the probability that subject $j$ is never selected as a control is $\prod_{i:j\in \mathcal{R}_i}
\left(
1-\frac{m}{\lvert\mathcal{R}_i\rvert}\Delta_i
\right),$ which gives the expression for $p_{0j}$ above. Let $p_j$ denote the probability that subject $j$ is included in the nested case-control sample as either a case or a control. Then $p_j= \Delta_j + (1-\Delta_j)p_{0j}$. The nested case-control sampling can be readily modified to accommodate additional matching. Suppose that controls are selected based on additional covariates $\widetilde{X}$, such that subject $j$ can be selected as a control for subject $i$ only if $\|\widetilde{X}_i-\widetilde{X}_j\|\leq a_0$ for some prespecified threshold $a_0$. The corresponding matched risk set for subject $i$ is then defined as $\mathcal{R}_i
=
\left\{
j:1\leq j\leq n,\;
Y_j\geq Y_i,\;
j\neq i,\;
\|\widetilde{X}_j-\widetilde{X}_i\|\leq a_0
\right\}.$

In our study, since we assumed strong monotonicity, we know for all individuals $Z_i = 0$, $A_{i,j} = 0$ for $j = 1,...,Y_i$. Therefore only a second stage sampling in the treatment arm is needed. Therefore matched risk set for subject $i$ with $Z_i = 1$ is modified as $$\mathcal{R}_i
=
\left\{
j:1\leq j\leq n,\;
Y_j\geq Y_i,\;
j\neq i,\; Z_j = 1,
\|\widetilde{X}_j-\widetilde{X}_i\|\leq a_0
\right\},$$
the probability that individual $j$ with $Z_j = 1$ is ever selected as a control is $ p_{0j}
    =
    1-\prod_{i:Z_i = 1,j\in \mathcal{R}_i}
    \left(
    1-\frac{m}{\lvert \mathcal{R}_i\rvert}\Delta_i
    \right)$, and the probability of being sampled is $p_j= (1-Z_j)+Z_j(\Delta_j + (1-\Delta_j)p_{0j})$.

 For estimation purposes, we will similarly implement the IPW approach for nested case-control sampling by weighting  individual $j$ by $R_j/{p}_j$. However, for nested case-control study, inference is challenging because of sampling without replacement and the dependence between cases and controls. We adapt the resampling procedure proposed by \citet{cai2013resampling} for inference, which is a multiplier-bootstrap-type resampling method for general M-estimator under a nested case-control design. The algorithm is described as follows:

\begin{breakablealgorithm}
\caption{Perturbation resampling for inference under nested case-control sampling}
\label{alg:ncc_resampling}
\footnotesize

\noindent
\textbf{Input:}
The phase-I cohort data $\mathcal{F}$, the observed nested case-control sample,
the risk sets $\{\mathcal{R}_i:\Delta_i=1\}$, the case-specific
control-selection indicators $R_{0ij}
=
1\{\text{subject $j$ is selected as a control for case $i$}\},$ and the number of perturbation replicates $B$. For subject $j$, define $R_{0j}
=
1-
\prod_{i:j\in\mathcal{R}_i}
\left(1-\Delta_iR_{0ij}\right),$ which indicates whether subject $j$ is selected as a control at least once.
The overall inclusion indicator is $R_j
=
\Delta_j+(1-\Delta_j)R_{0j}.$

\vspace{0.5em}
\noindent
\textbf{Step I: Compute the original estimator.}

For each subject $j$, calculate  overall inclusion probability is $p_j$ and the inverse probability weight is $w_j=\frac{R_j}{p_j}.$ Using the observed nested case-control sample and the weights
$\{w_j\}_{j=1}^n$, obtain the estimator $\widehat{\theta}$ and the corresponding
plug-in estimator $\widehat{\mathrm{ACOATE}}(t)$.

\vspace{0.5em}
\noindent
\textbf{Step II: Generate perturbed sampling weights.}

For each perturbation replicate $b=1,\ldots,B$, perform the following steps.

\begin{enumerate}

\item
Generate mutually independent perturbation variables
$I_{ij}^{(b)}$ satisfying $\mathbbm{E}\left[I_{ij}^{(b)}\right]=1,
\operatorname{Var}(I_{ij}^{(b)})=\sigma^2,$
for all required $(i,j)$ pairs.

\item
For each subject $j$ with $Z_j = 1$, define the perturbed control-selection contribution 
\[
R_{0j}^{*(b)}
=
1-
\prod_{i:j\in\mathcal{R}_i,Z_i = 1}
\left\{
1-\Delta_iR_{0ij}I_{ij}^{(b)}
\right\}.
\]

\item
For each case $i$, define the perturbed number of sampled controls as
$M_i^{*(b)}
=
\sum_{\ell\in\mathcal{R}_i}
R_{0i\ell}I_{i\ell}^{(b)}.$ For each subject $j$, define
\[
G_j^{*(b)}
=
\prod_{\substack{i:j\in\mathcal{R}_i\\\Delta_i=1,Z_j = 1}}
\left(
1-\frac{M_i^{*(b)}}{|\mathcal{R}_i|}
\right).
\]
The perturbed probability that subject $j$ is selected as a control at least
once is then
\[
p_{0j}^{*(b)}
=
1-G_j^{*(b)}
=
1-
\prod_{\substack{i:j\in\mathcal{R}_i\\\Delta_i=1,Z_i = 1}}
\left(
1-
\frac{
\sum_{\ell\in\mathcal{R}_i}
R_{0i\ell}I_{i\ell}^{(b)}
}{
|\mathcal{R}_i|
}
\right).
\]

\item
Define the perturbed overall inclusion probability by
\[
p_j^{*(b)}
=
Z_j(\Delta_j+(1-\Delta_j)p_{0j}^{*(b)})+(1-Z_j),
\]
and the perturbed inclusion contribution by
\[
R_j^{*(b)}
=
Z_j(\Delta_jI_{jj}^{(b)}
+
(1-\Delta_j)R_{0j}^{*(b)})+(1-Z_j)I_{jj}^{(b)}.
\]
The perturbed inverse probability weight is $w_j^{*(b)}
=
\frac{R_j^{*(b)}}{p_j^{*(b)}}.$ For subjects not included in the observed nested case-control sample,
set $w_j^{*(b)}=0$.

\end{enumerate}

\vspace{0.5em}
\noindent
\textbf{Step III: Re-estimate the model under the perturbed weights.}

Using the observed nested case-control sample and the perturbed weights
$\{w_j^{*(b)}\}_{j=1}^n$, apply the same estimation procedure as in the
original analysis to obtain $\Tilde{\theta}^{*(b)}$, then calculate $\widehat{\theta}^{*(b)} = \widehat{\theta} + \frac{\Tilde{\theta}^{*(b)}-\widehat{\theta}}{\sigma}$. Use $\widehat{\theta}^{*(b)}$ to obtain $\widehat{\mathrm{ACOATE}}^{*(b)}(t).$

Repeat Steps II--III for $b=1,\ldots,B$.

\vspace{0.5em}
\noindent
\textbf{Step IV: Estimate uncertainty.}

% Because the perturbation variables have variance $\sigma^2$, the perturbation
% variance must be rescaled by $\sigma^2$. 
Let
\[
\overline{\mathrm{ACOATE}}^{*}(t)
=
\frac{1}{B}
\sum_{b=1}^B
\widehat{\mathrm{ACOATE}}^{*(b)}(t).
\]
The standard error is estimated by
\[
\widehat{\operatorname{se}}
\left\{
\widehat{\mathrm{ACOATE}}(t)
\right\}
=
\left[
\frac{1}{B-1}
\sum_{b=1}^{B}
\left(
\widehat{\mathrm{ACOATE}}^{*(b)}(t)
-
\overline{\mathrm{ACOATE}}^{*}(t)
\right)^{2}
\right]^{1/2}.
\]
Confidence intervals can be constructed from their empirical quantiles.

\end{breakablealgorithm}

\section{Simulation}
\subsection{Data-generating processes}

We consider two data-generating processes: one with covariate-dependent
model parameters and one without covariates. In both
settings, each participant is followed for $K=8$ visits, and the full-cohort
sample size is either $N=2000$ or $N=4000$. Treatment assignment is generated
as $Z_i\sim\operatorname{Bernoulli}(0.5)$. At each visit, the latent principal
stratum $S_{ik}$ takes one of two values: never-taker ($NT$) or complier ($CO$).
Observed treatment uptake is determined by $ A_{ik}=I(S_{ik}=CO)Z_i.$ Therefore, never-takers do not take treatment under either assignment, whereas compliers take treatment only when assigned to the treatment arm.

For the covariate-dependent setting, we independently generate $X_{i1}\sim\operatorname{Bernoulli}(0.5),
    X_{i2}\sim N(0,1),
    X_{i3}\sim N(0,1).$ Let $\mathbf{X}_i^{\mathsf{T}}=(1,X_{i1},X_{i2},X_{i3})$. The initial probability
of being a complier and the time-homogeneous transition probabilities are
generated from
\begin{align*}
    &\operatorname{logit}(P(S_{i1}=CO\mid\mathbf X_i)) =\operatorname{logit}(0.7)+0.35X_{i1}-0.25X_{i2}+0.20X_{i3},\\
    &\operatorname{logit}(P(S_{ik}=CO\mid S_{i,k-1}=NT,\mathbf X_i))=\operatorname{logit}(0.4)+0.25X_{i1}-0.20X_{i2}+0.15X_{i3},\\
    &\operatorname{logit}(P(S_{ik}=CO\mid S_{i,k-1}=CO,\mathbf X_i))=\operatorname{logit}(0.7)+0.20X_{i1}+0.15X_{i2}-0.15X_{i3},
    \quad k=2,\ldots,8.
\end{align*}
The discrete-time event hazards are
\begin{align*}
    &\operatorname{logit}(P(T_i=k\mid T_i\geq k,S_{ik}=NT,\mathbf X_i))=-4.25+0.10X_{i1}+0.15X_{i2}-0.10X_{i3},\\
    &\operatorname{logit}(P(T_i=k\mid T_i\geq k,S_{ik}=CO,Z_i=0,\mathbf X_i))=-2.70+0.20X_{i1}+0.15X_{i2}-0.10X_{i3},\\
    &\operatorname{logit}(P(T_i=k\mid T_i\geq k,S_{ik}=CO,Z_i=1,\mathbf X_i))=-5.65+0.20X_{i1}+0.15X_{i2}-0.10X_{i3}.
\end{align*}
The visit-specific censoring hazard depends on treatment assignment and the
covariates according to
\begin{align*}
    &\operatorname{logit}(P(C_i=k\mid C_i\geq k,Z_i,\mathbf X_i))=\operatorname{logit}(0.05)+0.25Z_i+0.15X_{i1}
      -0.10X_{i2}+0.10X_{i3}.
\end{align*}

For the no-covariate setting, the initial and transition probabilities are
constant:
\begin{align*}
    P(S_{i1}=CO)=0.7,
    P(S_{ik}=CO\mid S_{i,k-1}=NT)=0.4,
    P(S_{ik}=CO\mid S_{i,k-1}=CO)=0.7.
\end{align*}
The event hazards for never-takers, compliers assigned to control, and
compliers assigned to treatment are $\operatorname{expit}(-4.25)$,
$\operatorname{expit}(-2.70)$, and $\operatorname{expit}(-5.65)$,
respectively. The censoring hazard is $0.05$ at each visit. An independent
auxiliary variable $X_i\sim\operatorname{Bernoulli}(0.5)$ is generated solely
for matching in the nested case-control sample.

We consider a full-cohort analysis and two outcome-dependent sampling
designs. In both sampled designs, all participants assigned to control
($Z_i=0$) are retained, and subsampling is applied only within the treatment
arm ($Z_i=1$). For case-cohort sampling, all treatment-arm cases are retained. Each
treatment-arm non-case is sampled independently with probability $0.0961$ in
the covariate-dependent setting and $0.0965$ in the no-covariate setting. For nested case-control sampling, each treatment-arm case at visit $k$ is
matched to as many as two controls sampled without replacement from the
treatment-arm risk set at that visit. Matching is exact on $X_{i1}$ in the
covariate-dependent setting and on the independent binary auxiliary variable
$X_i$ in the no-covariate setting. The resulting analysis sample contains the
entire control arm, all treatment-arm cases, and all treatment-arm individuals
selected at least once as matched controls.

For each generated dataset, we fit the proposed maximum likelihood estimator
using (i) the full trial cohort, (ii) the case-cohort sample, and (iii) the
nested case-control sample. We record estimates of the initial-state,
transition, and event-hazard regression coefficients, together with the
plug-in $\mathrm{ACOATE}(K)$.

Uncertainty is quantified using 500 bootstrap replicates and percentile-based
95\% confidence intervals. Cohort and case-cohort inference used ordinary
subject resampling. For the nested case-control analysis, we use independent
$\operatorname{Uniform}(0.9,1.1)$ perturbation multipliers. Because these
multipliers have mean one and variance $1/300$, bootstrap deviations are
multiplied by $\sqrt{300}$; $\mathrm{ACOATE}(K)$ is then recomputed
from each adjusted parameter vector.

\subsection{ACOATE results}

Table~\ref{tab:simulation-acoate} summarizes the performance of the ACOATE
estimator across 1,000 simulation replicates. The population ACOATE is
$0.0726$ under the covariate-dependent data-generating process and $0.0683$
under the no-covariate data-generating process. ACOATE is estimated with
little bias under all three study designs. Increasing the full-cohort size from $N=2000$ to $N=4000$ reduces
the empirical standard deviation by approximately $30\%$ in every setting.
The bootstrap standard errors closely track the empirical standard
deviations for the cohort analyses. For nested case-control analyses using the
$\operatorname{Uniform}(0.9,1.1)$ multipliers, the ratios of the mean bootstrap
standard error to the empirical standard deviation range from $1.052$ to
$1.068$. Overall,
empirical coverage ranges from $0.939$ to $0.963$ and is close to the nominal
$95\%$ level.

\begin{table}[htbp]
  \centering
  \caption{Simulation performance of the ACOATE estimator}
  \label{tab:simulation-acoate}
  \small
  \setlength{\tabcolsep}{5pt}
  \begin{tabular}{llrrrrr}
  \toprule
  DGP & $N$ & Design & Bias & Boot. SE & Emp. SD & Coverage \\
  \midrule
  \multirow{6}{*}{No covariate}
    & \multirow{3}{*}{2000} & Cohort      & $-0.0001$ & 0.0186 & 0.0181 & 0.939 \\
    &                       & Case-cohort & 0.0001    & 0.0207 & 0.0184 & 0.957 \\
    &                       & NCC         & 0.0001    & 0.0195 & 0.0182 & 0.951 \\
  \cmidrule(lr){2-7}
    & \multirow{3}{*}{4000} & Cohort      & 0.0000 & 0.0132 & 0.0127 & 0.948 \\
    &                       & Case-cohort & 0.0001 & 0.0145 & 0.0129 & 0.962 \\
    &                       & NCC         & 0.0001 & 0.0135 & 0.0128 & 0.952 \\
  \midrule
  \multirow{6}{*}{Covariate}
    & \multirow{3}{*}{2000} & Cohort      & 0.0014 & 0.0188 & 0.0183 & 0.952 \\
    &                       & Case-cohort & 0.0014 & 0.0215 & 0.0189 & 0.963 \\
    &                       & NCC         & 0.0014 & 0.0197 & 0.0184 & 0.954 \\
  \cmidrule(lr){2-7}
    & \multirow{3}{*}{4000} & Cohort      & 0.0007 & 0.0132 & 0.0126 & 0.945 \\
    &                       & Case-cohort & 0.0007 & 0.0147 & 0.0130 & 0.956 \\
    &                       & NCC         & 0.0006 & 0.0135 & 0.0128 & 0.949 \\
  \bottomrule
\end{tabular}
  \begin{minipage}{0.94\textwidth}
    \footnotesize
    Boot. SE is the mean bootstrap standard error, Emp. SD is
    the empirical standard deviation across simulation replicates, and NCC
    denotes the nested case-control design. NCC inference uses
    $\operatorname{Uniform}(0.9,1.1)$ perturbation multipliers with the
    variance adjustment described in the text. Coverage is based on the 95\%
    bootstrap percentile confidence interval.
  \end{minipage}
\end{table}

\section{Revisiting the Partners PrEP and  iPrEx studies}
\subsection{The Partners PrEP study}

The Partners PrEP study was a phase 3, randomized, double blind clinical trial evaluating oral antiretroviral therapy among HIV-1–serodiscordant heterosexual couples \citep{baeten2012antiretroviral}. 
Participants were randomized to the once-daily tenofovir (TDF), TDF-FTC, or placebo. 
Nested within the randomized trial, a case–cohort design was implemented in the active PrEP arms (i.e., TDF and TDF-FTC arms) to assess the association between HIV infection and plasma concentrations
of tenofovir.
A subcohort of 200 participants was randomly selected (100 from the TDF arm and 100 from the TDF–FTC arm), and all 30 HIV seroconverters in the active arms were included as cases (17 from the TDF arm and 13 from the TDF–FTC arm) \citep{donnell2014hiv}.

Here we focus on evaluating the treatment effects of TDF-FTC compared to placebo.
Because the placebo-controlled comparison was halted on July 10, 2011 following review and direction from the Data and Safety Monitoring Board, we restricted the randomized comparison to data collected prior to that date.
Participants with missing outcome data were excluded from the analysis.
We use the study visits  at months 6, 12, 18, 24, 30, and 36, yielding 
$K = 6$ scheduled visits. 
Missing plasma tenofovir concentrations among participants in the TDF-FTC arm were imputed using the nearest measurement.
Overall, 5\% of tenofovir concentration measurements in the TDF-FTC arm were imputed.

The final analysis dataset included 1,681 participants: 113 in the TDF–FTC arm, including 13 seroconverters, and 1,568 in the placebo arm, including 52 seroconverters.
Because participants in the placebo arm did not have access to PrEP, their plasma tenofovir concentrations were known to be zero, and they were therefore assigned a design weight of 1.
Design weights for participants in the TDF–FTC arm were calculated according to the case–cohort sampling scheme.
Three baseline covariates were included in the models: sex, age, and number of sex acts in the last month. Parameter estimation was conducted under the constraint that the covariate slopes in the models for $\lambda_{CO,0,k}$ and $\lambda_{CO,1,k}$ are equal. 

\begin{figure}
    \centering
    \includegraphics[width=0.9\linewidth]{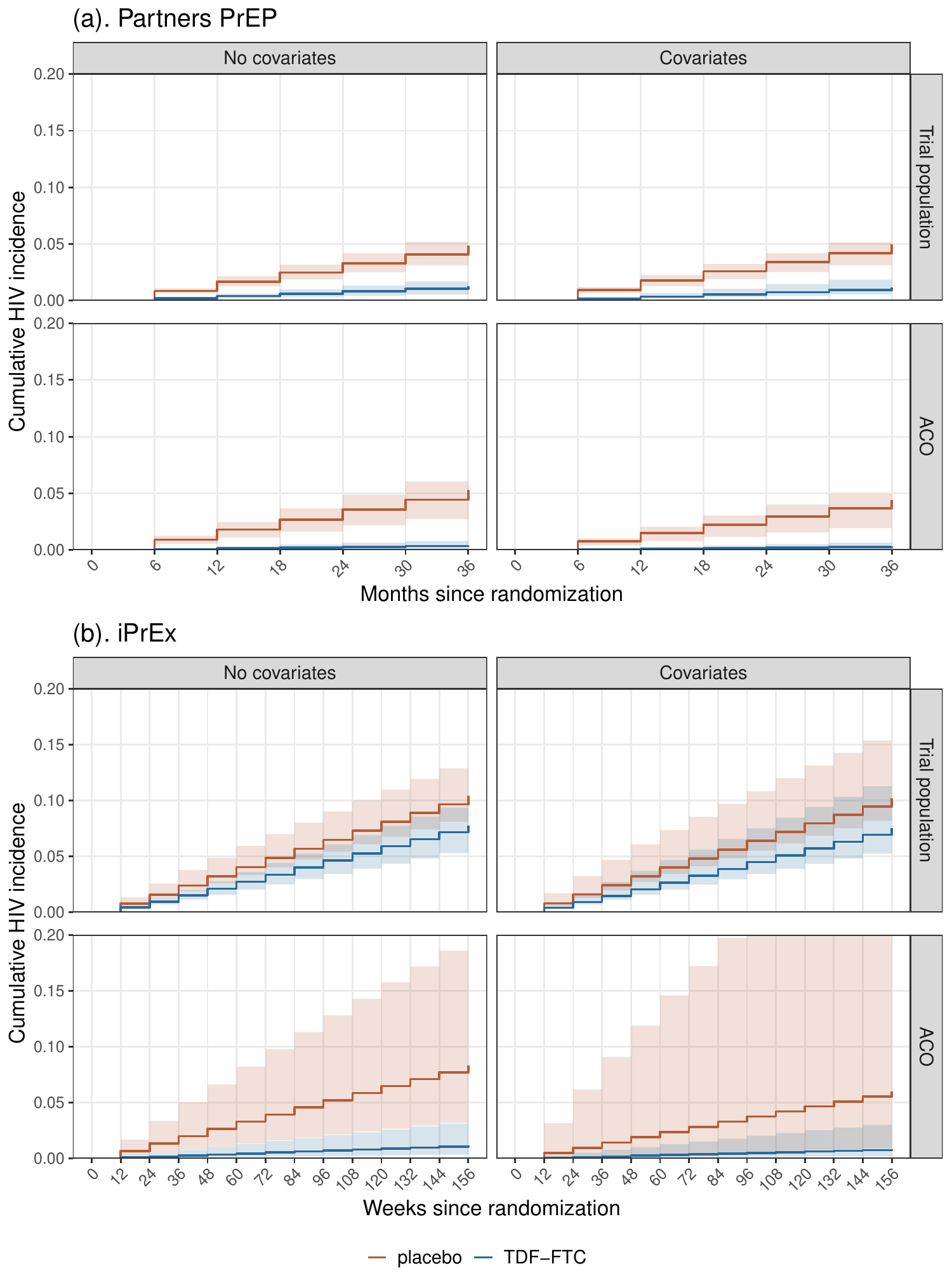}
    \captionsetup{font=small}
    \caption{Model-based cumulative HIV incidence in the trial population and among always-compliers.  The contrast of the two curves reflects ITT effect for trial population or ACOATE for always-compliers. Results are shown for (a) Partners PrEP (case-cohort design) and (b) iPrEx (nested case-control design). Within each study, the top row shows estimates for the full analysis population and the bottom row shows estimates for always-compliers (ACO). The left and right columns show estimates without and with baseline covariate adjustment, respectively. Shaded regions indicate pointwise 95\% bootstrap percentile confidence intervals calculated from converged replicates. Follow-up is measured in months for Partners PrEP and weeks for iPrEx. Confidence limits exceeding 0.20 are clipped.}
    \label{fig:incidence curve}
\end{figure}

Figure \ref{fig:incidence curve}(a) presents the estimated cumulative HIV incidence under assignment to TDF–FTC or placebo in the trial population and among always-compliers. Estimated incidence was lower under TDF–FTC throughout follow-up. The relative reduction in cumulative incidence was more pronounced among always-compliers than in the trial population. Covariate adjustment did not change the direction of these contrasts, although it lowered the estimated incidence under both assignments among always-compliers.

Without covariate adjustment, the ACOATE for TDF-FTC is estimated to be 0.074 ($95\% \text{CI}:[0, 0.194]$), and the proportion of always-compliers is estimated as 45.3\%.
After adjusting for baseline covariates, the ACOATE is estimated as 0.067 ($95\% \text{CI}:[0, 0.213]$), and the proportion of always-compliers is estimated as 49.5\%. 

These results indicate that among participants who would adhere to their assigned TDF-FTC treatment at all 6 visits, consistent PrEP use is associated with an approximately $93\%$ reduction in HIV risk compared with the hypothetical scenario in which PrEP is not used.
Supplementary Figures S.1–S.2 show that, with the outcome horizon fixed at 36 months, the estimated PCOATE risk ratios decrease as the compliance window lengthens, alongside a decline in the corresponding principal-stratum proportions.

\subsection{The iPrEx study}
The iPrEx study was a randomized, double-blind, placebo-controlled trial comparing daily TDF–FTC with placebo among men and transgender women who have sex with men \citep{grant2010preexposure}. A total of 2,499 participants were randomized and followed monthly for a median of 87 weeks. In the final analysis, 83 HIV infections were observed in the placebo arm and 48 in the TDF–FTC arm.

A nested case–control study was conducted within the TDF–FTC arm to evaluate the association between drug exposure and HIV infection \citep{anderson2012emtricitabine}. For each visit at which HIV infection was detected among cases, three HIV-negative controls were selected from the active arm at the same study site: two selected at random and one selected from participants reporting unprotected receptive anal intercourse during a recall period prior to specimen collection.

For the present analysis, we restricted attention to the two randomly selected controls, for whom selection probabilities can be straightforwardly calculated. This resulted in a total of 125 individuals from the TDF–FTC arm. Plasma tenofovir concentrations were measured at 12-week intervals. {We include 13 visits, at weeks:
12, 24, 36, 48, 60, 72, 84, 96, 108, 120, 132, 144, 156 weeks in our analysis.
Overall, 11.5\% of visits had missing plasma tenofovir measurements. Missing concentrations were imputed using the most recent available measurement.  In preparing this analysis, we identified 12 selected controls that did not satisfy the risk-set definition used here and replaced them with controls who belonged to the corresponding risk set and had measured plasma tenofovir. Furthermore, we also impute 29 missing education values with mode imputation.}
During the trial, TDF–FTC had not yet been approved for PrEP, and access outside the trial was restricted. Moreover, plasma testing of 80 placebo-arm samples detected no tenofovir, providing empirical support for the assumption of no active-drug uptake in the placebo arm. Accordingly, plasma tenofovir concentrations were set to zero at all visits for placebo-arm participants.

Design weights for participants in the TDF–FTC arm were calculated according to the nested case–control sampling scheme. Three baseline covariates were included in the models: age, education, and number of partners. 
Similar to the Partners PrEP study, parameter estimation was conducted under the constraint that the covariate slopes in the models for $\lambda_{CO,0,k}$ and $\lambda_{CO,1,k}$ are equal.

Figure \ref{fig:incidence curve}(b) presents the estimated cumulative HIV incidence under assignment to TDF–FTC or placebo in the trial population and among always-compliers for iPrEx study. We similarly find that estimated incidence was lower under TDF–FTC throughout follow-up and the relative reduction in cumulative incidence was more pronounced among always-compliers than in the trial population. Uncertainty was greater for the always-complier estimates in iPrEx study, especially for the placebo curve, indicating limited precision in estimating absolute HIV risk in this latent subgroup.

Without adjusting for covariates, the ACOATE is estimated to be 0.138 ($95\%$ CI: 0.030,0.514), and the proportion of always-compliers is estimated as 1.77\%.
After adjustment for covariates, the ACOATE is estimated to be 0.134 ($95\%$ CI: 0.029, 0.867), and the proportion of always-compliers is estimated as 2.34\%. 
These results indicate that, among participants who would adhere to their assigned TDF-FTC treatment at all 13 visits, consistent PrEP use is associated with an approximately $86\%$-$87\%$ reduction in HIV risk compared with the hypothetical scenario in which PrEP is not used.
As in Partners PrEP, the estimated PCOATE risk ratios decrease as the compliance window lengthens, although the corresponding principal-stratum proportions decline more sharply in iPrEx (Supplementary Figures S.3–S.4). The low compliance rate may explain the uncertainty in estimating cumulative HIV incidence and ACOATE.

Although the two trials enrolled different populations and their ITT
estimates differed substantially, the estimated ACOATEs in both
correspond to large risk reductions among always-compliers
(approximately 93\% in Partners PrEP and 86--87\% in iPrEx). This is
consistent with the hypothesis that differences in adherence account
for part of the difference in trial-level efficacy, although other differences between the trials may also
contribute as
discussed in Section~\ref{sec:discussion}.

\section{Discussion}
\label{sec:discussion}
Nonadherence is a common intercurrent event in randomized clinical trials and complicates the interpretation of treatment effects because randomized assignment may differ substantially from treatment actually received. In this paper, we developed a principal-stratification framework for randomized trials with time-varying nonadherence and survival outcomes. Our target estimand is the treatment effect among always-compliers, defined as participants who would comply with their randomized assignment throughout follow-up. Under an HMM for the latent compliance process, we showed that ACOATE is identified from the observed data distribution. We further proposed moment and likelihood-based estimators and extended the framework to case-cohort and nested case-control sampling, which are particularly relevant when longitudinal adherence biomarkers are measured only for a subset of trial participants.

The ACOATE estimand provides a complementary perspective to the conventional ITT analysis. The ITT effect preserves the randomized comparison and measures the effect of treatment assignment. In contrast, the ACOATE estimand can be interpreted as a treatment effect within a latent subgroup for whom assignment and treatment uptake remain aligned throughout follow-up. Therefore, we are able to estimate the per-protocol effect among always-compliers. However, this interpretation comes at a cost. As the duration of follow-up increases, remaining a complier at every visit becomes increasingly restrictive, and the proportion of the always-complier stratum may decrease. Moreover, the definition of this stratum depends partly on the schedule at which adherence is assessed. Consequently, treatment-effect estimates within the always-complier stratum should ideally be interpreted together with the estimated proportion of that stratum. The partial always-complier effects provide an additional way to study the tradeoff between conditioning on increasingly sustained adherence histories and retaining a broader target population, with the ITT effect and the always-complier effect representing two endpoints of this family of estimands. 

The applications to Partners PrEP and iPrEx illustrate the potential scientific value of this perspective. The original trial-level ITT estimates differed substantially between these two studies despite evaluation of the same TDF--FTC intervention \citep{grant2010preexposure,baeten2012antiretroviral}, while the estimated effects among always-compliers in our analyses were considerably more similar. In Partners PrEP, sustained TDF--FTC use among always-compliers was associated with an estimated reduction in HIV risk of approximately 93\%, whereas the corresponding estimated reduction in iPrEx was approximately 86--87\%, depending on covariate adjustment. This pattern is consistent with the hypothesis that differences in adherence contributed importantly to the apparent heterogeneity in trial-level efficacy. However, these analyses should not be interpreted as a formal decomposition of the difference between the two trials. Partners PrEP and iPrEx differed in enrolled populations, follow-up schedules, adherence measurement, phase-II sampling designs, and other features that may also contribute to treatment-effect heterogeneity. Rather, the comparison illustrates how an adherence-specific principal-stratum estimand can provide information complementary to the ITT estimand when treatment uptake differs markedly across studies. This observation is conceptually related to the findings of \citet{angrist2023instrumental}, who reported greater stability of complier effects than intention-to-screen effects across several cancer-screening trials. Whether principal-stratum treatment effects are systematically more stable across settings than the ITT effect is an interesting question for future empirical investigation.

\section*{Acknowledgements}
This work was supported by the U.S. National Institutes of Health grants
R01AI177078, R37AI029168, and UM1AI068617. Scientific computing at
the Fred Hutch is supported by ORIP (S10OD028685).
We used ChatGPT (OpenAI) to assist with the preparation of this manuscript.

\onehalfspacing
\spacingset{.55}
\bibliographystyle{apalike}
\bibliography{paper-ref}

\spacingset{1.6}
\newpage
\begin{center}
\section*{Supplement to Principal Treatment Effects With Time-Varying Nonadherence: Instrumented Hidden Markov Models for Survival Outcomes}
\end{center}

\renewcommand{\thesection}{S\arabic{section}}
\setcounter{page}{1}
\setcounter{section}{0}

\renewcommand{\thefigure}{S.\arabic{figure}}

\setcounter{figure}{0}

\renewcommand{\thedefinition}{S\arabic{definition}}

\setcounter{definition}{0}

\renewcommand{\theproposition}{S\arabic{proposition}}

\setcounter{proposition}{0}

\renewcommand{\theexample}{S\arabic{example}}

\setcounter{example}{0}

\renewcommand{\thetable}{S\arabic{table}}
\setcounter{table}{0}

\renewcommand{\theremark}{S\arabic{remark}}
\setcounter{remark}{0}

\section{Proofs for theoretical results}
\subsection{Proof of Lemma 1}
\begin{proof}

Recall that we define the visit-specific hazard $h_{s,z,j}(x)
=
P\left(
T(z)=j
\mid
T(z)\ge j,\,
S_j=s,\,
X=x
\right).$ By Assumption \ref{Assumption: Transient effect},
\begin{equation}
\label{eq:survival_given_states}
P\left(
T(z)\ge k
\mid
S_{1:K}=s_{1:K},X=x
\right)
=
\prod_{j=1}^{k-1}
\left(1-h_{s_j,z,j}(x)\right).
\end{equation}
In particular, the survival probability up to visit $k$ depends on
the principal-stratum trajectory only through $S_{1:k-1}$. We first prove part 1. Consider first conditioning on the entire past
$S_{1:k-1}$. Let $B=\{S_{k_1:k_2}=s_{k_1:k_2}\}, k\le k_1\le k_2.$
We first show that
\[
P(T(z)\ge k\mid B,S_{1:k-1}=s_{1:k-1},X=x)
=
\prod_{j=1}^{k-1}
(1-h_{s_j,z,j}(x)).
\]

By the discrete-time survival factorization,
\begin{align*}
& P(T(z)\ge k
\mid
B,S_{1:k-1}=s_{1:k-1},X=x)\\
\qquad =&
\prod_{j=1}^{k-1}
P(T(z)\ge j+1
\mid
T(z)\ge j,
B,S_{1:k-1}=s_{1:k-1},X=x)\\
\qquad =&
\prod_{j=1}^{k-1}
\left[
1-
P(T(z)=j
\mid
T(z)\ge j,
B,S_{1:k-1}=s_{1:k-1},X=x)
\right].
\end{align*}
Therefore, it suffices to show that, for each $j<k$,
\begin{equation}
\label{eq:hazard-given-future-block}
P(T(z)=j
\mid
T(z)\ge j,
B,S_{1:k-1}=s_{1:k-1},X=x)
=
h_{s_j,z,j}(x).
\end{equation}

Let $S_{\mathcal M}$ denote the components of $S_{1:K}$ that are
not fixed by $S_{1:k-1}=s_{1:k-1}$. By the law of total probability,
\begin{align*}
& P\{T(z)=j
\mid
T(z)\ge j,
B,S_{1:k-1}=s_{1:k-1},X=x\}\\
=&
\sum_{s_{\mathcal M}}
P(T(z)=j
\mid
T(z)\ge j,
S_{\mathcal M}=s_{\mathcal M},
B,
S_{1:k-1}=s_{1:k-1},
X=x)\\
\qquad\qquad&\times
P(S_{\mathcal M}=s_{\mathcal M}
\mid
T(z)\ge j,
B,
S_{1:k-1}=s_{1:k-1},
X=x).
\end{align*}

Once $S_{\mathcal M}$, $B$, and $S_{1:k-1}$ are specified, the
entire principal-stratum trajectory $S_{1:K}$ is specified. Hence,
by Assumption 5,
\begin{align*}
& P(T(z)=j
\mid
T(z)\ge j,
S_{\mathcal M}=s_{\mathcal M},
B,
S_{1:k-1}=s_{1:k-1},
X=x)\\
\qquad =&
P(T(z)=j
\mid
T(z)\ge j,S_j=s_j,X=x)\\
\qquad =&
h_{s_j,z,j}(x).
\end{align*}
Since the right-hand side does not depend on $s_{\mathcal M}$,
we obtain
\begin{align*}
& P(T(z)=j
\mid
T(z)\ge j,
B,S_{1:k-1}=s_{1:k-1},X=x)\\
&=
h_{s_j,z,j}(x)
\sum_{s_{\mathcal M}}
P\{S_{\mathcal M}=s_{\mathcal M}
\mid
T(z)\ge j,
B,
S_{1:k-1}=s_{1:k-1},
X=x\}\\
&=
h_{s_j,z,j}(x),
\end{align*}
which proves \eqref{eq:hazard-given-future-block}. Therefore,
\begin{align*}
 P(T(z)\ge k
\mid
B,S_{1:k-1}=s_{1:k-1},X=x) =
\prod_{j=1}^{k-1}
(1-h_{s_j,z,j}(x)).
\end{align*}

By the same argument, without conditioning on $B$,
\[
P(T(z)\ge k
\mid
S_{1:k-1}=s_{1:k-1},X=x)
=
\prod_{j=1}^{k-1}
(1-h_{s_j,z,j}(x)).
\]
Hence,
\[
P\{T(z)\ge k
\mid
B,S_{1:k-1}=s_{1:k-1},X=x\}
=
P\{T(z)\ge k
\mid
S_{1:k-1}=s_{1:k-1},X=x\}.
\]

By the Markov property in Assumption \ref{Assumption: Markov},
\begin{align}
\label{eq:future_markov}
P\left(
S_{k_1:k_2}=s_{k_1:k_2}
\mid
S_{1:k-1}=s_{1:k-1},
X=x
\right) \nonumber  =
P\left(
S_{k_1:k_2}=s_{k_1:k_2}
\mid
S_{k-1}=s_{k-1},
X=x
\right).
\end{align}

Hence, letting $H=\{S_{1:k-1}=s_{1:k-1}\}$. We have already shown that $P\{T(z)\ge k\mid B,H,X=x\}
=
P\{T(z)\ge k\mid H,X=x\}.$ Therefore, by Bayes' rule and assuming
$P\{T(z)\ge k\mid H,X=x\}>0$,
\begin{align*}
&P\left(
B
\mid
H,T(z)\ge k,X=x
\right)\\
=&
\frac{
P\{T(z)\ge k\mid B,H,X=x\}
P(B\mid H,X=x)
}{
P\{T(z)\ge k\mid H,X=x\}
}\\
=&
P(B\mid H,X=x).
\end{align*}
That is,
\begin{align*}
&P\left(
S_{k_1:k_2}=s_{k_1:k_2}
\mid
S_{1:k-1}=s_{1:k-1},
T(z)\ge k,
X=x
\right)
\nonumber  =
P\left(
S_{k_1:k_2}=s_{k_1:k_2}
\mid
S_{1:k-1}=s_{1:k-1},
X=x
\right).
\end{align*}

It remains to simplify the conditioning on the principal-stratum
history. By Assumption \ref{Assumption: Markov}, for any realization
$s_k,\ldots,s_{k_1-1}$,
\begin{align*}
P\left(
S_{k:k_2}=s_{k:k_2}
\mid
S_{1:k-1}=s_{1:k-1},
X=x
\right)=
\prod_{j=k}^{k_2}
q_{s_{j-1},s_j,j}(x).
\end{align*}
Hence,
\begin{align*}
P\left(
S_{k_1:k_2}=s_{k_1:k_2}
\mid
S_{1:k-1}=s_{1:k-1},
X=x
\right)=
\sum_{s_k,\ldots,s_{k_1-1}}
\prod_{j=k}^{k_2}
q_{s_{j-1},s_j,j}(x).
\end{align*}
The right-hand side depends on
$s_{1:k-1}$ only through $s_{k-1}$. Therefore,
\begin{align}
P\left(
S_{k_1:k_2}=s_{k_1:k_2}
\mid
S_{1:k-1}=s_{1:k-1},
X=x
\right)  =
P\left(
S_{k_1:k_2}=s_{k_1:k_2}
\mid
S_{k-1}=s_{k-1},
X=x
\right).
\end{align}

Therefore we have,
\begin{equation}
P\left(
S_{k_1:k_2}=s_{k_1:k_2}
\mid
S_{1:k-1}=s_{1:k-1},
T(z)\ge k,
X=x
\right)
=
P\left(
S_{k_1:k_2}=s_{k_1:k_2}
\mid
S_{k-1}=s_{k-1},
X=x
\right).
\end{equation}

We now derive the result for $S_{k_3:k-1}$, where $k_3\le k-1$.
By the law of iterated expectations,
\begin{align*}
& P\left(
S_{k_1:k_2}=s_{k_1:k_2}
\mid
S_{k_3:k-1}=s_{k_3:k-1},
T(z)\ge k,
X=x
\right) \\
=&
\mathbbm{E}\Big[
P\left(
S_{k_1:k_2}=s_{k_1:k_2}
\mid
S_{1:k-1},
T(z)\ge k,
X=x
\right)
\Bigm|
S_{k_3:k-1}=s_{k_3:k-1},
T(z)\ge k,
X=x
\Big]\\
=&\mathbbm{E}\Big[
P\left(
S_{k_1:k_2}=s_{k_1:k_2}
\mid
S_{k-1},
X=x
\right)
\Bigm|
S_{k_3:k-1}=s_{k_3:k-1},
T(z)\ge k,
X=x
\Big] \\
=&
P\left(
S_{k_1:k_2}=s_{k_1:k_2}
\mid
S_{k-1}=s_{k-1},
X=x
\right),
\end{align*}
where the last line is because $S_{k-1}$ is contained in $S_{k_3:k-1}$. Taking $k_3=k-1$ also gives
\[
P\left(
S_{k_1:k_2}=s_{k_1:k_2}
\mid
S_{k-1}=s_{k-1},
T(z)\ge k,
X=x
\right)
=
P\left(
S_{k_1:k_2}=s_{k_1:k_2}
\mid
S_{k-1}=s_{k-1},
X=x
\right).
\]
This proves part 1.

For part 2, first consider $S_{k:K}=s_{k:K}$. By Assumption \ref{Assumption: Transient effect},
\begin{align}
\label{eq:event_given_future_path}
& P\left(
T(z)=k_2
\mid
S_{1:K}=s_{1:K},
T(z)\ge k,
X=x
\right)=
\left[
\prod_{j=k}^{k_2-1}
\left(1-h_{s_j,z,j}(x)\right)
\right]
h_{s_{k_2},z,k_2}(x),
\end{align}
where the product is defined to be one when $k_2=k$.
Importantly, the right-hand side of
\eqref{eq:event_given_future_path} does not depend on the principal-stratum trajectory before visit \(k\).

Therefore,
\begin{align*}
& P\left(
S_{k:K}=s_{k:K},
T(z)=k_2
\mid
S_{1:k-1}=s_{1:k-1},
T(z)\ge k,
X=x
\right) \\
=&
P\left(
T(z)=k_2
\mid
S_{1:K}=s_{1:K},
T(z)\ge k,
X=x
\right) \\
&\times
P\left(
S_{k:K}=s_{k:K}
\mid
S_{1:k-1}=s_{1:k-1},
T(z)\ge k,
X=x
\right).
\end{align*}
By part 1,
\[
P\left(
S_{k:K}=s_{k:K}
\mid
S_{1:k-1}=s_{1:k-1},
T(z)\ge k,
X=x
\right)
=
P\left(
S_{k:K}=s_{k:K}
\mid
S_{k-1}=s_{k-1},
X=x
\right).
\]
Together with \eqref{eq:event_given_future_path}, the preceding joint
probability depends on the past $S_{1:k-1}$ only through $S_{k-1}$.
Therefore,
\begin{align*}
& P\left(
S_{k:K}=s_{k:K},
T(z)=k_2
\mid
S_{1:k-1}=s_{1:k-1},
T(z)\ge k,
X=x
\right) \\
 =&
P\left(
S_{k:K}=s_{k:K},
T(z)=k_2
\mid
S_{k-1}=s_{k-1},
T(z)\ge k,
X=x
\right).
\end{align*}
Finally, summing over the components of $S_{k:K}$ that are not
contained in $S_{k:k_1}$ gives
\begin{align*}
& P\left(
S_{k:k_1}=s_{k:k_1},
T(z)=k_2
\mid
S_{1:k-1}=s_{1:k-1},
T(z)\ge k,
X=x
\right) \\
 = &
P\left(
S_{k:k_1}=s_{k:k_1},
T(z)=k_2
\mid
S_{k-1}=s_{k-1},
T(z)\ge k,
X=x
\right),
\end{align*}
which proves part 2.
\end{proof}

\subsection{Proof for Lemma \ref{lemma: identification of parameters}}
\begin{proof}
    \noindent\textbf{Part (\romannumeral 1):}
    \begin{align*}
        &P(A_1=0|Z=1,X) = P(A_1(Z=1)=0\vert X) = P(S_1=NT\vert X ) = p_{\mathrm{NT}}(X).
    \end{align*}
    We used consistency for the first equality, IV independence of the second equality and the strong monotonicity assumption for the third equality.

    \noindent\textbf{Part (\romannumeral 2):}
    We prove the third equation; the other equations follow analogously.
    \begin{align*}
        &P(T=k|A_k = 0,Z=0,Y\geq k,X)\\
        =&P(T(Z=0)=k|A_k(Z=0) = 0,T(Z=0)\geq k,C(Z=0)\geq k,Z=0,X)\\
        =&P(T(Z=0)=k|A_k(Z=0) = 0,T(Z=0)\geq k,C(Z=0)\geq k,X)\\
        =&P(T(Z=0)=k|A_k(Z=0) = 0,T(Z=0)\geq k,X)\\
        =&P(T(Z=0)=k|S\in\{CO,NT\},T(Z=0)\geq k,X)\\
        =&\lambda_{\mathrm{CO},0,k}(X)P(S_k = CO|T(0)\geq k,X) + \lambda_{\mathrm{NT},k}(X)P(S_k = NT|T(0)\geq k,X),
    \end{align*}
    where the first equality is due to consistency, the second equality is due to IV independence, the third equality is due to conditional independence censoring, the fourth equality is due to law of total probability. Now we prove the recursive formula. We define the following simplified notations:
    \begin{align*}
        &\pi_{s,k}^{(z)}(x)
=
P\{S_k=s\mid T(z)\ge k,X=x\},
s\in\{\mathrm{NT},\mathrm{CO}\},\\
&h_{s,z,k}(x)
=
P(T(z)=k
\mid
T(z)\ge k,S_k=s,X=x).
    \end{align*}
For $k\ge2$,
\begin{align*}
& P(S_k=s,T(z)\ge k
\mid
T(z)\ge k-1,X=x)\\
=&
\sum_{r\in\{\mathrm{NT},\mathrm{CO}\}}
P(S_{k-1}=r\mid T(z)\ge k-1,X=x)\\
\times&
P(T(z)\ge k
\mid
S_{k-1}=r,T(z)\ge k-1,X=x)\\
\times&
P(S_k=s
\mid
S_{k-1}=r,T(z)\ge k,X=x).
\end{align*}
By Assumption \ref{Assumption: Transient effect},
\[
P(T(z)\ge k
\mid
S_{k-1}=r,T(z)\ge k-1,X=x)
=
1-h_{r,z,k-1}(x),
\]
and by Lemma~1,
\[
P(S_k=s
\mid
S_{k-1}=r,T(z)\ge k,X=x)
=
P(S_k=s\mid S_{k-1}=r,X=x)
=
q_{r,s,k}(x).
\]
Therefore,
\begin{align*}
& P(S_k=s,T(z)\ge k
\mid
T(z)\ge k-1,X=x)\\
=&
\sum_{r\in\{\mathrm{NT},\mathrm{CO}\}}
\pi_{r,k-1}^{(z)}(x)
(1-h_{r,z,k-1}(x))
q_{r,s,k}(x).
\end{align*}
Similarly,
\begin{align*}
&P\{T(z)\ge k\mid T(z)\ge k-1,X=x\}
=
\sum_{r\in\{\mathrm{NT},\mathrm{CO}\}}
\pi_{r,k-1}^{(z)}(x)
(1-h_{r,z,k-1}(x)).
\end{align*}
Dividing the preceding two expressions yields
\begin{equation}
\label{eq:survivor-state-recursion}
\pi_{s,k}^{(z)}(x)
=
\frac{
\displaystyle
\sum_{r\in\{\mathrm{NT},\mathrm{CO}\}}
\pi_{r,k-1}^{(z)}(x)
(1-h_{r,z,k-1}(x))
q_{r,s,k}(x)
}{
\displaystyle
\sum_{r\in\{\mathrm{NT},\mathrm{CO}\}}
\pi_{r,k-1}^{(z)}(x)
(1-h_{r,z,k-1}(x))
}.
\end{equation}
Here $h_{\mathrm{NT},z,k}(x)=\lambda_{\mathrm{NT},k}(x),
h_{\mathrm{CO},0,k}(x)=\lambda_{\mathrm{CO},0,k}(x),
h_{\mathrm{CO},1,k}(x)=\lambda_{\mathrm{CO},1,k}(x)$.
At $k=1$, $\pi_{\mathrm{NT},1}^{(z)}(x)=p_{\mathrm{NT}}(x),
\pi_{\mathrm{CO},1}^{(z)}(x)=p_{\mathrm{CO}}(x).$
Consequently, $\lambda_{\mathrm{CO},0,1}(x)$ is identified from the control-arm
mixture equation. Given
$\lambda_{\mathrm{CO},0,1}(x),\ldots,\lambda_{\mathrm{CO},0,k-1}(x)$,
equation~\eqref{eq:survivor-state-recursion} identifies
$\pi_{\mathrm{NT},k}^{(0)}(x)$ and
$\pi_{\mathrm{CO},k}^{(0)}(x)$, and hence
\[
\lambda_{\mathrm{CO},0,k}(x)
=
\frac{
P(T=k\mid A_k=0,Z=0,Y\ge k,X=x)
-
\lambda_{\mathrm{NT},k}(x)\pi_{\mathrm{NT},k}^{(0)}(x)
}{
\pi_{\mathrm{CO},k}^{(0)}(x)
},
\]
where the denominator is positive by Assumption 6. Thus
$\lambda_{\mathrm{CO},0,k}(x)$ is identified recursively for all
$k=1,\ldots,K$.

    \noindent\textbf{Part (\romannumeral 3):} We prove the first equality; the second follows analogously.  Direct calculation gives
    \begin{align*}
&P(A_k=0 \mid A_{k-1}=0, Z=1, Y\ge k, X) \\
 = &
P(S_k=\mathrm{NT}
\mid
S_{k-1}=\mathrm{NT}, T(1)\ge k, X) \\
 = &
P(S_k=\mathrm{NT}\mid S_{k-1}=\mathrm{NT},X) \\
= &
q_{\mathrm{NT},\mathrm{NT},k}(X).
\end{align*}
    where the last equality is due to Lemma \ref{lemma:lem_markov_property}.
\end{proof}

\subsection{Identifying covariate distribution}
\label{subsec:Identifying covariate distribution}
\begin{proof}[Proof of Proposition \ref{prop:aco_covariates}]
By the conditional Markov property,
\[
P({S}_{1:K}={CO}_{1:K}\mid X=x)
=
p_{\mathrm{CO}}(x)
\prod_{k=2}^{K}q_{\mathrm{CO},\mathrm{CO},k}(x).
\]
Under Assumptions~1--6, Lemma~2 identifies the initial and transition
probabilities as $p_{\mathrm{CO}}(x)
=
P(A_1=1\mid Z=1,X=x)$ and, for $k=2,\ldots,K$,
\[
q_{\mathrm{CO},\mathrm{CO},k}(x)
=
P(A_k=1\mid A_{k-1}=1,Z=1,Y\geq k,X=x).
\]
Thus, $P({S}_{1:K}={CO}_{1:K}\mid X=x)=r(x)$ is identified.
By iterated expectation,
\[
\mathbbm{E}[g(X)\mathbf{1}_{{S}_{1:K}={CO}_{1:K}}]
=
\mathbbm{E}[g(X)P({S}_{1:K}={CO}_{1:K}\mid X)]
=
\mathbbm{E}[g(X)r(X)],
\]
and $P({S}_{1:K}={CO}_{1:K})=\mathbbm{E}[r(X)]>0,$ where the strict inequality follows from the positivity assumptions.
Dividing these expressions establishes the result.
\end{proof}

\begin{proposition}[Identification of covariate distributions among partial compliers]
\label{prop:partial_complier_covariates}
For $r\in\{1,\ldots,K\}$, define the partial-complier stratum
\[
\mathrm{PCO}_r=\{S_1=\cdots=S_r=\mathrm{CO}\},
\]
and let $\mathrm{PCO}_0$ denote the full population. Under Assumptions~1--6,
define
\[
w_r(x)=
\begin{cases}
1, & r=0,\\[3pt]
p_{\mathrm{CO}}(x)
\displaystyle\prod_{j=2}^{r}q_{\mathrm{CO},\mathrm{CO},j}(x),
& r=1,\ldots,K,
\end{cases}
\]
where an empty product equals one. Then, for every measurable
set $B$, the covariate distribution within $\mathrm{PCO}_r$ is identified by $P(X\in B\mid \mathrm{PCO}_r)
=
\frac{\int_B w_r(x)\,dF_X(x)}
     {\int w_r(x)\,dF_X(x)}.$ More generally, for any measurable function $g$ satisfying
$\mathbbm{E}[|g(X)|]<\infty$,
\[
\mathbbm{E}[g(X)\mid \mathrm{PCO}_r]
=
\frac{\mathbbm{E}[g(X)w_r(X)]}{\mathbbm{E}[w_r(X)]}.
\]
For $r\geq 1$, the weight has the observed-data representation
\[
w_r(x)
=
P(A_1=1\mid Z=1,X=x)
\prod_{j=2}^{r}
P(A_j=1\mid A_{j-1}=1,Z=1,Y\geq j,X=x).
\]
\end{proposition}

\begin{proof}
For $r\geq 1$, the conditional Markov property implies
\[
P(\mathrm{PCO}_r\mid X=x)
=
p_{\mathrm{CO}}(x)
\prod_{j=2}^{r}q_{\mathrm{CO},\mathrm{CO},j}(x)
=
w_r(x).
\]
For $r=0$, this equality holds by definition.
The initial and transition probabilities, and hence $w_r(x)$,
are identified by Lemma~2. Positivity ensures
$P(\mathrm{PCO}_r)=\mathbbm E[w_r(X)]>0$. Therefore, iterated expectation gives
\[
\mathbbm{E}[g(X)\mid \mathrm{PCO}_r]
=
\frac{\mathbbm{E}[g(X)\mathbf{1}_{\mathrm{PCO}_r}]}{P(\mathrm{PCO}_r)}
=
\frac{\mathbbm{E}[g(X)P(\mathrm{PCO}_r\mid X)]}{\mathbbm{E}[P(\mathrm{PCO}_r\mid X)]}
=
\frac{\mathbbm{E}[g(X)w_r(X)]}{\mathbbm{E}[w_r(X)]}.
\]
Taking $g(X)=\mathbf{1}\{X\in B\}$ establishes the
distributional result.
\end{proof}

\section{EM algorithm for Maximum likelihood estimation}
\subsection{The derivations}

The likelihood function is
\begin{align*}
    & \prod_{i = 1}^n p(Y_i,\Delta_i,{A}_{i,1:Y_i},Z_i)\\
    \propto & \prod_{i = 1}^n p(Y_i,\Delta_i,{A}_{i,1:Y_i}|Z_i)\\
    = & \prod_{i = 1}^n\sum_{{S}_{i,1:Y_i}\in {A}_{i,1:Y_i}} p(Y_i,\Delta_i,{S}_{i,1:Y_i}|Z_i)\\
    \propto & \prod_{i = 1}^n \Bigg\{\sum_{{S}_{i,1:Y_i}\in {A}_{i,1:Y_i}}\Bigg[\prod_{j = 1}^{Y_i-1}(1-\lambda(S_{ij},Z_i))\lambda(S_{i,Y_i},Z_i)\Bigg]^{\Delta_i}\\
    &\times\Bigg[\prod_{j = 1}^{Y_i}(1-\lambda(S_{ij},Z_i))\Bigg]^{(1-\Delta_i)} p_{S_{i1}}\prod_{j = 2}^{Y_i}q_{i,S_{ij-1}S_{i,j},j}\Bigg\} 
\end{align*}

The joint likelihood of observed data and principal strata for participant $i$ can be written as
\begin{align*}
    \prod_{i=1}^n\Bigg[\prod_{j = 1}^{Y_i-1}(1-\lambda(S_{ij},Z_i))\lambda(S_{i,Y_i},Z_i)\Bigg]^{\Delta_i}
    \times\Bigg[\prod_{j = 1}^{Y_i}(1-\lambda(S_{ij},Z_i))\Bigg]^{(1-\Delta_i)} p{(S_{i1})}\prod_{j = 2}^{Y_i}p(S_{ij}|S_{i,j-1})
\end{align*}

For a compatible latent trajectory, the complete-data log-likelihood, omitting censoring factors, is
\begin{align*}
\sum_{i=1}^n\Bigg[&\log p_{S_{i1}}(X_i)+\sum_{j=2}^{Y_i}\log q_{S_{i,j-1},S_{ij},j}(X_i)\\
&+\sum_{j=1}^{Y_i}\{D_{ij}\log\lambda_{S_{ij},Z_i,j}(X_i)
+(1-D_{ij})\log(1-\lambda_{S_{ij},Z_i,j}(X_i))\}\Bigg],
\end{align*}
where $D_{ij}=I(j=Y_i,\Delta_i=1)$. Incompatible trajectories have zero likelihood. 

\subsection{E-step}
In the E-step, we need to calculate the expected log-likelihood with respect to the conditional distribution of principal strata given observed data, where the conditional distribution of principal strata given observed data is parameterized by the estimated parameter from last iteration. At iteration \(m+1\), using the parameter estimates from iteration \(m\): $p^{(m)}(s_{i,1}),p^{(m)}(s_{i,j}|s_{i,j-1})$ and $\lambda^{(m)}(s_{ij},z)$. We use $\theta^{(m)}$ to denote the estimates from $m-$th step, then the expected complete data log-likelihood is

\begin{align}
Q(\theta|\theta^{(m)})=&\sum_{i=1}^n\Bigg\{\sum_{s_1}\log p(s_1)p(s_1|O_i;\theta^{(m)})+\sum_{j=2}^{Y_i}\sum_{s_{j},s_{j-1}}^{}\log p(s_{j}|s_{j-1})p(s_{j-1},s_j|O_i;\theta^{(m)})\\
    + & \Delta_i\Big[\sum_{j = 1}^{{Y_i}-1}\sum_{s_j}\log(1-\lambda(s_j,Z_i))p(s_j|O_i;\theta^{(m)})+\sum_{s_{Y_i}}\log \lambda(s_{Y_i},Z_i)p(s_{Y_i}|O_i;\theta^{(m)})\Big]\\
    + & (1-\Delta_i)\Big[\sum_{j = 1}^{Y_i}\sum_{s_j}\log(1-\lambda(s_j,Z_i))p(s_j|O_i;\theta^{(m)})\Big]\Bigg\} \label{equ:log likelihood}
\end{align}

\subsubsection{Forward--backward algorithm for the E-step}

Let $\mathcal{S}=\{\mathrm{NT},\mathrm{CO}\}$ denote the state space of the latent principal stratum. For subject $i$, let $O_i=(X_i,Z_i,A_{i,1:Y_i},Y_i,\Delta_i)$ denote the observed data, where $Y_i$ is the index of the last observed visit. For $s\in\mathcal{S}$, define the initial probability $p_s(X_i)
=
P(S_{i1}=s\mid X_i),$  and, for $r,s\in\mathcal{S}$ and $j=2,\ldots,Y_i$, define the transition
probability $q_{r,s,j}(X_i)
=
P(S_{ij}=s\mid S_{i,j-1}=r,X_i).$
We write the emission probabilities as $\lambda_{s,z,j}(X_i)
=
P\{T_i(z)=j
\mid
T_i(z)\ge j,S_{ij}=s,X_i\}$ for the state-specific discrete-time event hazard. In particular, $\lambda_{\mathrm{NT},z,j}(X_i)
=
\lambda_{\mathrm{NT},j}(X_i),$ $\lambda_{\mathrm{CO},0,j}(X_i)
=
\lambda_{\mathrm{CO},0,j}(X_i),$ and $\lambda_{\mathrm{CO},1,j}(X_i)
=
\lambda_{\mathrm{CO},1,j}(X_i).$ Under strong monotonicity, observed treatment uptake satisfies $A_{ij}=Z_i I(S_{ij}=\mathrm{CO}).$

Define the compatibility indicator $c_{ij}(s)
=
I\left\{
A_{ij}=Z_i I(s=\mathrm{CO})
\right\}.$ Also define $D_{ij}
=
I(j=Y_i,\Delta_i=1),$ so that $D_{ij}=1$ only when visit $j$ is the terminal visit and the
event is observed. Define the visit-specific observed-data contribution
given state $s$ by
\begin{equation}
\label{eq:g_ij_def}
g_{ij}(s)
=
c_{ij}(s)
\lambda_{s,Z_i,j}(X_i)^{D_{ij}}
\{1-\lambda_{s,Z_i,j}(X_i)\}^{1-D_{ij}}.
\end{equation}
Equivalently,
\[
g_{ij}(s)
=
\begin{cases}
c_{ij}(s)\{1-\lambda_{s,Z_i,j}(X_i)\},
& j<Y_i,\\[1mm]
c_{ij}(s)\lambda_{s,Z_i,Y_i}(X_i),
& j=Y_i,\ \Delta_i=1,\\[1mm]
c_{ij}(s)\{1-\lambda_{s,Z_i,Y_i}(X_i)\},
& j=Y_i,\ \Delta_i=0.
\end{cases}
\]

Under conditional independent censoring, factors involving only the
censoring distribution can be omitted from the likelihood for the HMM
parameters. Hence, up to a multiplicative factor not depending on the
latent-state trajectory, the complete-data likelihood contribution for
subject $i$ and latent trajectory
$s_{1:Y_i}=(s_1,\ldots,s_{Y_i})$ is
\begin{equation}
\label{eq:path_likelihood}
\ell_i(s_{1:Y_i};\theta)
=
p_{s_1}(X_i)
g_{i1}(s_1)
\prod_{j=2}^{Y_i}
q_{s_{j-1},s_j,j}(X_i)
g_{ij}(s_j).
\end{equation}

Therefore, the observed-data likelihood contribution of subject $i$ is
\begin{equation}
\label{eq:observed_likelihood_i}
L_i(\theta)
=
\sum_{s_{1:Y_i}\in\mathcal{S}^{Y_i}}
\ell_i(s_{1:Y_i};\theta).
\end{equation}

\subsubsection*{Forward algorithm}

For $j=1,\ldots,Y_i$ and $s\in\mathcal{S}$, define
\begin{equation}
\label{eq:alpha_definition}
\alpha_{ij}(s)
=
\sum_{s_{1:j-1}\in\mathcal{S}^{j-1}}
p_{s_1}(X_i)
g_{i1}(s_1)
\prod_{\ell=2}^{j}
q_{s_{\ell-1},s_\ell,\ell}(X_i)
g_{i\ell}(s_\ell),
\end{equation}
where $s_j=s$ is held fixed. Thus, $\alpha_{ij}(s)$ is the sum of the
likelihood contributions of all latent-state trajectories up to visit
$j$ that end in state $s$. For $j=1$, there is no previous state to sum over, and hence
\begin{equation}
\label{eq:alpha_initial}
\alpha_{i1}(s)
=
p_s(X_i)g_{i1}(s).
\end{equation}

For $j\ge2$, by definition,
\begin{align*}
\alpha_{ij}(s)
&=
\sum_{s_{1:j-1}}
p_{s_1}(X_i)
g_{i1}(s_1)
\prod_{\ell=2}^{j}
q_{s_{\ell-1},s_\ell,\ell}(X_i)
g_{i\ell}(s_\ell).
\end{align*}
Separating the terms corresponding to visit $j$ gives
\begin{align*}
\alpha_{ij}(s)
&=
g_{ij}(s)
\sum_{s_{1:j-1}}
p_{s_1}(X_i)
g_{i1}(s_1)
\left\{
\prod_{\ell=2}^{j-1}
q_{s_{\ell-1},s_\ell,\ell}(X_i)
g_{i\ell}(s_\ell)
\right\}
q_{s_{j-1}s,j}(X_i).
\end{align*}
We may partition the summation according to the value of
$S_{i,j-1}=r$. Therefore,
\begin{align*}
\alpha_{ij}(s)
&=
g_{ij}(s)
\sum_{r\in\mathcal{S}}
q_{r,s,j}(X_i)
\sum_{s_{1:j-2}}
p_{s_1}(X_i)
g_{i1}(s_1)
\prod_{\ell=2}^{j-1}
q_{s_{\ell-1},s_\ell,\ell}(X_i)
g_{i\ell}(s_\ell).
\end{align*}
The inner summation is exactly $\alpha_{i,j-1}(r)$. Hence
\begin{equation}
\label{eq:forward_recursion}
\alpha_{ij}(s)
=
g_{ij}(s)
\sum_{r\in\mathcal{S}}
\alpha_{i,j-1}(r)
q_{r,s,j}(X_i),
j=2,\ldots,Y_i.
\end{equation}

At the terminal visit,
\begin{align*}
\sum_{s\in\mathcal{S}}
\alpha_{iY_i}(s)
&=
\sum_{s_{1:Y_i}}
p_{s_1}(X_i)
g_{i1}(s_1)
\prod_{j=2}^{Y_i}
q_{s_{j-1},s_j,j}(X_i)
g_{ij}(s_j)=
L_i(\theta).
\end{align*}
Therefore we have the following equality:
\begin{equation}
\label{eq:forward_likelihood}
L_i(\theta)
=
\sum_{s\in\mathcal{S}}
\alpha_{iY_i}(s).
\end{equation}

\subsubsection*{Backward recursion}

For $j=1,\ldots,Y_i$ and $r\in\mathcal{S}$, define
\begin{equation}
\label{eq:beta_definition}
\beta_{ij}(r)
=
\sum_{s_{j+1:Y_i}\in\mathcal{S}^{Y_i-j}}
\prod_{\ell=j+1}^{Y_i}
q_{s_{\ell-1},s_\ell,\ell}(X_i)
g_{i\ell}(s_\ell),
\end{equation}
where $s_j=r$ is held fixed. Therefore, $\beta_{ij}(r)$ sums the likelihood contributions of all possible
latent-state trajectories after visit $j$, conditional on
$S_{ij}=r$. At $j=Y_i$, there are no future latent states or observations. Using the
convention that an empty product equals one,
\begin{equation}
\label{eq:beta_terminal}
\beta_{iY_i}(r)=1,
r\in\mathcal{S}.
\end{equation}

For $j<Y_i$, starting from the definition,
\begin{align*}
\beta_{ij}(r)
&=
\sum_{s_{j+1:Y_i}}
\prod_{\ell=j+1}^{Y_i}
q_{s_{\ell-1},s_\ell,\ell}(X_i)
g_{i\ell}(s_\ell).
\end{align*}
Partitioning the summation according to the next state
$S_{i,j+1}=s$ gives
\begin{align*}
\beta_{ij}(r)
&=
\sum_{s\in\mathcal{S}}
q_{r,s,j+1}(X_i)
g_{i,j+1}(s) \times
\sum_{s_{j+2:Y_i}}
\prod_{\ell=j+2}^{Y_i}
q_{s_{\ell-1},s_\ell,\ell}(X_i)
g_{i\ell}(s_\ell).
\end{align*}
The inner summation is precisely $\beta_{i,j+1}(s)$. Therefore,
\begin{equation}
\label{eq:backward_recursion}
\beta_{ij}(r)
=
\sum_{s\in\mathcal{S}}
q_{r,s,j+1}(X_i)
g_{i,j+1}(s)
\beta_{i,j+1}(s),
j=Y_i-1,\ldots,1.
\end{equation}

\subsubsection*{Posterior probability of a single latent state}

We next show how the forward and backward quantities can be combined to
obtain the posterior distribution of $S_{ij}$. Fix $s\in\mathcal{S}$. By the definitions of $\alpha_{ij}(s)$ and
$\beta_{ij}(s)$,
\begin{align*}
&\alpha_{ij}(s)\beta_{ij}(s)
=
\left[
\sum_{s_{1:j-1}}
p_{s_1}(X_i)
g_{i1}(s_1)
\prod_{\ell=2}^{j}
q_{s_{\ell-1},s_\ell,\ell}(X_i)
g_{i\ell}(s_\ell)
\right]\times
\left[
\sum_{s_{j+1:Y_i}}
\prod_{\ell=j+1}^{Y_i}
q_{s_{\ell-1},s_\ell,\ell}(X_i)
g_{i\ell}(s_\ell)
\right],
\end{align*}
where $s_j=s$ is fixed. Since the summation indices $s_{1:j-1}$ and $s_{j+1:Y_i}$ are
disjoint, the product of these two finite sums can be written as a
double sum:
\begin{align*}
\alpha_{ij}(s)\beta_{ij}(s)
&=
\sum_{s_{1:j-1}}
\sum_{s_{j+1:Y_i}}
p_{s_1}(X_i)
g_{i1}(s_1)
\prod_{\ell=2}^{Y_i}
q_{s_{\ell-1},s_\ell,\ell}(X_i)
g_{i\ell}(s_\ell)\\
&=
\sum_{\substack{s_{1:Y_i}:\\s_j=s}}
\ell_i(s_{1:Y_i};\theta).
\end{align*}
Thus,
\begin{equation}
\label{eq:alpha_beta_joint}
\alpha_{ij}(s)\beta_{ij}(s)
=
\sum_{\substack{s_{1:Y_i}:\\s_j=s}}
\ell_i(s_{1:Y_i};\theta).
\end{equation}

Summing \eqref{eq:alpha_beta_joint} over $s\in\mathcal{S}$ gives
\begin{align*}
\sum_{s\in\mathcal{S}}
\alpha_{ij}(s)\beta_{ij}(s)
&=
\sum_{s\in\mathcal{S}}
\sum_{\substack{s_{1:Y_i}:\\s_j=s}}
\ell_i(s_{1:Y_i};\theta)=
\sum_{s_{1:Y_i}}
\ell_i(s_{1:Y_i};\theta)=
L_i(\theta).
\end{align*}
Therefore,
\begin{equation}
\label{eq:alpha_beta_likelihood}
L_i(\theta)
=
\sum_{s\in\mathcal{S}}
\alpha_{ij}(s)\beta_{ij}(s),j=1,\ldots,Y_i.
\end{equation}

By Bayes' rule,
\begin{align*}
P(S_{ij}=s\mid O_i;\theta)=
\frac{
P(S_{ij}=s,O_i;\theta)
}{
P(O_i;\theta)
}=
\frac{
\alpha_{ij}(s)\beta_{ij}(s)
}{
\sum_{r\in\mathcal{S}}
\alpha_{ij}(r)\beta_{ij}(r)
}.
\end{align*}
Hence, defining
\[
\gamma_{ij}(s)
=
P(S_{ij}=s\mid O_i;\theta),
\]
we obtain
\begin{equation}
\label{eq:gamma}
\gamma_{ij}(s)
=
\frac{
\alpha_{ij}(s)\beta_{ij}(s)
}{
L_i(\theta)
}
=
\frac{
\alpha_{ij}(s)\beta_{ij}(s)
}{
\displaystyle
\sum_{r\in\mathcal{S}}
\alpha_{ij}(r)\beta_{ij}(r)
}.
\end{equation}

\subsubsection*{Posterior probability of two adjacent latent states}

For $j=2,\ldots,Y_i$ and $r,s\in\mathcal{S}$, define
\[
\xi_{ij}(r,s)
=
P(S_{i,j-1}=r,S_{ij}=s\mid O_i;\theta).
\]

We first derive the joint likelihood contribution associated with the 
event $\{S_{i,j-1}=r,S_{ij}=s\}.$ By definition,
\begin{align*}
&\alpha_{i,j-1}(r)
q_{r,s,j}(X_i)
g_{ij}(s)
\beta_{ij}(s)
\\
=&
\left[
\sum_{s_{1:j-2}}
p_{s_1}(X_i)
g_{i1}(s_1)
\prod_{\ell=2}^{j-1}
q_{s_{\ell-1},s_\ell,\ell}(X_i)
g_{i\ell}(s_\ell)
\right]
q_{r,s,j}(X_i)
g_{ij}(s) \times
\left[
\sum_{s_{j+1:Y_i}}
\prod_{\ell=j+1}^{Y_i}
q_{s_{\ell-1},s_\ell,\ell}(X_i)
g_{i\ell}(s_\ell)
\right].
\end{align*}
Since $s_{j-1}=r$ and $s_j=s$ are fixed, the preceding expression
equals
\begin{align*}
&\sum_{\substack{s_{1:Y_i}:\\
s_{j-1}=r,\ s_j=s}}
p_{s_1}(X_i)
g_{i1}(s_1)
\prod_{\ell=2}^{Y_i}
q_{s_{\ell-1},s_\ell,\ell}(X_i)
g_{i\ell}(s_\ell)
=
\sum_{\substack{s_{1:Y_i}:\\
s_{j-1}=r,\ s_j=s}}
\ell_i(s_{1:Y_i};\theta).
\end{align*}
Therefore,
\begin{equation}
\label{eq:pair_joint_likelihood}
\alpha_{i,j-1}(r)
q_{r,s,j}(X_i)
g_{ij}(s)
\beta_{ij}(s)
=
\sum_{\substack{s_{1:Y_i}:\\
s_{j-1}=r,\ s_j=s}}
\ell_i(s_{1:Y_i};\theta).
\end{equation}

Summing \eqref{eq:pair_joint_likelihood} over all
$r,s\in\mathcal{S}$ gives
\begin{equation}
\label{eq:pair_denominator}
\sum_{r,s\in\mathcal{S}}
\alpha_{i,j-1}(r)
q_{r,s,j}(X_i)
g_{ij}(s)
\beta_{ij}(s)
=
L_i(\theta).
\end{equation}

Therefore, by Bayes' rule,
\begin{align*}
\xi_{ij}(r,s)
&=
P(S_{i,j-1}=r,S_{ij}=s\mid O_i;\theta)=
\frac{
\alpha_{i,j-1}(r)
q_{r,s,j}(X_i)
g_{ij}(s)
\beta_{ij}(s)
}{
L_i(\theta)
}.
\end{align*}
Equivalently,
\begin{equation}
\label{eq:xi}
\xi_{ij}(r,s)
=
\frac{
\alpha_{i,j-1}(r)
q_{r,s,j}(X_i)
g_{ij}(s)
\beta_{ij}(s)
}{
\displaystyle
\sum_{r',s'\in\mathcal{S}}
\alpha_{i,j-1}(r')
q_{r's',j}(X_i)
g_{ij}(s')
\beta_{ij}(s')
}.
\end{equation}

Therefore, the forward--backward recursions
\eqref{eq:forward_recursion} and \eqref{eq:backward_recursion}
provide all posterior probabilities required in the E-step:
\[
\gamma_{ij}(s)
=
P(S_{ij}=s\mid O_i;\theta)
\]
and
\[
\xi_{ij}(r,s)
=
P(S_{i,j-1}=r,S_{ij}=s\mid O_i;\theta).
\]

At EM iteration $m$, these quantities are evaluated at the current
parameter estimate $\theta^{(m)}$, yielding
\[
\gamma_{ij}^{(m)}(s)
=
P(S_{ij}=s\mid O_i;\theta^{(m)})
\]
and
\[
\xi_{ij}^{(m)}(r,s)
=
P(S_{i,j-1}=r,S_{ij}=s\mid O_i;\theta^{(m)}).
\]
They are then used to construct the expected complete-data
log-likelihood in the M-step.

\subsubsection{M-step}

At the $m$th iteration, the E-step provides the posterior state
probabilities $\gamma_{ij}^{(m)}(s)
=
P(S_{ij}=s\mid O_i;\theta^{(m)}), s\in\mathcal S,$ and the posterior transition probabilities $\xi_{ij}^{(m)}(r,s)
=
P(S_{i,j-1}=r,S_{ij}=s\mid O_i;\theta^{(m)}),
r,s\in\mathcal S, j=2,\ldots,Y_i,$ where $\mathcal S=\{\mathrm{NT},\mathrm{CO}\}$. Let $w_i$ denote a
subject-specific analysis weight. For a full-cohort analysis, $w_i=1$;
for the two-stage sampling designs considered in Section 4, $w_i$ is
the corresponding inverse-probability sampling weight. The expected complete-data log-likelihood, up to terms that do not
depend on the model parameters, is
\begin{align}
Q(\theta\mid\theta^{(m)})
=&
\sum_{i=1}^n w_i
\Bigg[
\sum_{s\in\mathcal S}
\gamma_{i1}^{(m)}(s)\log p_s(X_i)
\nonumber\\
&\quad+
\sum_{j=2}^{Y_i}
\sum_{r,s\in\mathcal S}
\xi_{ij}^{(m)}(r,s)
\log q_{r,s,j}(X_i)
\nonumber\\
&\quad+
\sum_{j=1}^{Y_i}
\sum_{s\in\mathcal S}
\gamma_{ij}^{(m)}(s)
\left\{
D_{ij}\log\lambda_{s,Z_i,j}(X_i)
+
(1-D_{ij})
\log\left[1-\lambda_{s,Z_i,j}(X_i)\right]
\right\}
\Bigg].
\label{eq:Mstep-Q}
\end{align}
Therefore, the parameters governing the initial probabilities,
transition probabilities, and event hazards can be updated separately.

\paragraph{Updating the initial probabilities.}

First suppose that there are no baseline covariates. Let $p_s=P(S_{i1}=s), s\in\mathcal S,$ with $\sum_{s\in\mathcal S}p_s=1$. The part of
\eqref{eq:Mstep-Q} involving the initial probabilities is $\sum_{i=1}^n
w_i
\sum_{s\in\mathcal S}
\gamma_{i1}^{(m)}(s)\log p_s.$ Using a Lagrange multiplier, the update is
\[
p_s^{(m+1)}
=
\frac{
\sum_{i=1}^n w_i\gamma_{i1}^{(m)}(s)
}{
\sum_{i=1}^n w_i
},
\qquad s\in\mathcal S.
\]

When baseline covariates are included, we model the probability of being
a complier at the first visit by
\[
p_{\mathrm{CO}}(X_i;\theta_p)
=
P(S_{i1}=\mathrm{CO}\mid X_i)
=
\operatorname{expit}(X_i^\top\theta_p),
\]
and $p_{\mathrm{NT}}(X_i;\theta_p)
=
1-p_{\mathrm{CO}}(X_i;\theta_p).$
The parameter $\theta_p$ is updated by maximizing
\begin{align*}
&
\sum_{i=1}^n w_i
\Big[
\gamma_{i1}^{(m)}(\mathrm{CO})
\log p_{\mathrm{CO}}(X_i;\theta_p)
+
\gamma_{i1}^{(m)}(\mathrm{NT})
\log\{1-p_{\mathrm{CO}}(X_i;\theta_p)\}
\Big].
\end{align*}
Equivalently, $\theta_p^{(m+1)}$ solves
\[
\sum_{i=1}^n
w_iX_i
\left\{
\gamma_{i1}^{(m)}(\mathrm{CO})
-
p_{\mathrm{CO}}(X_i;\theta_p)
\right\}
=0.
\]
Thus, the update can be obtained by fitting a weighted logistic
regression with fractional outcome
$\gamma_{i1}^{(m)}(\mathrm{CO})$.

\paragraph{Updating the transition probabilities.}

First consider homogeneous transition probabilities
\[
q_{r,s}
=
P(S_{ij}=s\mid S_{i,j-1}=r),
\qquad r,s\in\mathcal S.
\]
For each $r\in\mathcal S$, the probabilities satisfy
$\sum_{s\in\mathcal S}q_{r,s}=1$. The corresponding update is
\[
q_{r,s}^{(m+1)}
=
\frac{
\displaystyle
\sum_{i=1}^n
w_i
\sum_{j=2}^{Y_i}
\xi_{ij}^{(m)}(r,s)
}{
\displaystyle
\sum_{i=1}^n
w_i
\sum_{j=2}^{Y_i}
\sum_{u\in\mathcal S}
\xi_{ij}^{(m)}(r,u)
}.
\]

With baseline covariates, we parameterize
\[
q_{\mathrm{NT},\mathrm{CO}}(X_i;\theta_{q,\mathrm{NT}})
=
P(S_{ij}=\mathrm{CO}
\mid S_{i,j-1}=\mathrm{NT},X_i)
=
\operatorname{expit}(X_i^\top\theta_{q,\mathrm{NT}})
\]
and
\[
q_{\mathrm{CO},\mathrm{CO}}(X_i;\theta_{q,\mathrm{CO}})
=
P(S_{ij}=\mathrm{CO}
\mid S_{i,j-1}=\mathrm{CO},X_i)
=
\operatorname{expit}(X_i^\top\theta_{q,\mathrm{CO}}).
\]
The remaining transition probabilities are
\[
q_{\mathrm{NT},\mathrm{NT}}(X_i;\theta_{q,\mathrm{NT}})
=
1-q_{\mathrm{NT},\mathrm{CO}}(X_i;\theta_{q,\mathrm{NT}})
\]
and
\[
q_{\mathrm{CO},\mathrm{NT}}(X_i;\theta_{q,\mathrm{CO}})
=
1-q_{\mathrm{CO},\mathrm{CO}}(X_i;\theta_{q,\mathrm{CO}}).
\]

The update for $\theta_{q,\mathrm{NT}}$ solves
\begin{align}
0
=
\sum_{i=1}^n
w_iX_i
\sum_{j=2}^{Y_i}
\Big[
&
\xi_{ij}^{(m)}(\mathrm{NT},\mathrm{CO})
\{1-q_{\mathrm{NT},\mathrm{CO}}
(X_i;\theta_{q,\mathrm{NT}})\}-
\xi_{ij}^{(m)}(\mathrm{NT},\mathrm{NT})
q_{\mathrm{NT},\mathrm{CO}}
(X_i;\theta_{q,\mathrm{NT}})
\Big],
\label{eq:Mstep-transition-NT}
\end{align}
and the update for $\theta_{q,\mathrm{CO}}$ solves
\begin{align}
0
=
\sum_{i=1}^n
w_iX_i
\sum_{j=2}^{Y_i}
\Big[
&
\xi_{ij}^{(m)}(\mathrm{CO},\mathrm{CO})
\{1-q_{\mathrm{CO},\mathrm{CO}}
(X_i;\theta_{q,\mathrm{CO}})\}-
\xi_{ij}^{(m)}(\mathrm{CO},\mathrm{NT})
q_{\mathrm{CO},\mathrm{CO}}
(X_i;\theta_{q,\mathrm{CO}})
\Big].
\label{eq:Mstep-transition-CO}
\end{align}
These equations are weighted logistic-regression score equations, with
the posterior expected transition counts supplied by the E-step.

If the transition probabilities are allowed to vary across visits, we
instead specify
\[
q_{\mathrm{NT},\mathrm{CO},j}(X_i;\theta_{q,\mathrm{NT},j})
=
\operatorname{expit}(X_i^\top\theta_{q,\mathrm{NT},j})
\]
and
\[
q_{\mathrm{CO},\mathrm{CO},j}(X_i;\theta_{q,\mathrm{CO},j})
=
\operatorname{expit}(X_i^\top\theta_{q,\mathrm{CO},j}).
\]
For a fixed visit $j\ge 2$, the corresponding score equations are
\begin{align*}
0
=
\sum_{i:Y_i\ge j}
w_iX_i
\Big[
&
\xi_{ij}^{(m)}(\mathrm{NT},\mathrm{CO})
\{1-q_{\mathrm{NT},\mathrm{CO},j}(X_i)\}-
\xi_{ij}^{(m)}(\mathrm{NT},\mathrm{NT})
q_{\mathrm{NT},\mathrm{CO},j}(X_i)
\Big]
\end{align*}
and
\begin{align*}
0
=
\sum_{i:Y_i\ge j}
w_iX_i
\Big[
&
\xi_{ij}^{(m)}(\mathrm{CO},\mathrm{CO})
\{1-q_{\mathrm{CO},\mathrm{CO},j}(X_i)\}-
\xi_{ij}^{(m)}(\mathrm{CO},\mathrm{NT})
q_{\mathrm{CO},\mathrm{CO},j}(X_i)
\Big].
\end{align*}

\paragraph{Updating the event hazards.}

Recall that, under the exclusion restriction and strong monotonicity,
there are three distinct event hazards:
\[
\lambda_{\mathrm{NT}}
=
P(T_i=j\mid T_i\ge j,S_{ij}=\mathrm{NT}),
\]
\[
\lambda_{\mathrm{CO},0}
=
P(T_i=j\mid T_i\ge j,S_{ij}=\mathrm{CO},Z_i=0),
\]
and
\[
\lambda_{\mathrm{CO},1}
=
P(T_i=j\mid T_i\ge j,S_{ij}=\mathrm{CO},Z_i=1).
\]

When these hazards are constant across visits and do not depend on
baseline covariates, the updates are
\[
\lambda_{\mathrm{NT}}^{(m+1)}
=
\frac{
\displaystyle
\sum_{i=1}^n
w_i\Delta_i
\gamma_{iY_i}^{(m)}(\mathrm{NT})
}{
\displaystyle
\sum_{i=1}^n
w_i
\sum_{j=1}^{Y_i}
\gamma_{ij}^{(m)}(\mathrm{NT})
},
\]
\[
\lambda_{\mathrm{CO},0}^{(m+1)}
=
\frac{
\displaystyle
\sum_{i=1}^n
w_i(1-Z_i)\Delta_i
\gamma_{iY_i}^{(m)}(\mathrm{CO})
}{
\displaystyle
\sum_{i=1}^n
w_i(1-Z_i)
\sum_{j=1}^{Y_i}
\gamma_{ij}^{(m)}(\mathrm{CO})
},
\]
and
\[
\lambda_{\mathrm{CO},1}^{(m+1)}
=
\frac{
\displaystyle
\sum_{i=1}^n
w_iZ_i\Delta_i
\gamma_{iY_i}^{(m)}(\mathrm{CO})
}{
\displaystyle
\sum_{i=1}^n
w_iZ_i
\sum_{j=1}^{Y_i}
\gamma_{ij}^{(m)}(\mathrm{CO})
}.
\]

When the event hazards depend on baseline covariates, we specify
\[
\lambda_{\mathrm{NT}}(X_i;\theta_{\lambda,\mathrm{NT}})
=
\operatorname{expit}(X_i^\top\theta_{\lambda,\mathrm{NT}}),\qquad \theta_{\lambda,\mathrm{NT}}=\theta_{\lambda,\mathrm{NT},0}=\theta_{\lambda,\mathrm{NT},1},
\]
\[
\lambda_{\mathrm{CO},0}(X_i;\theta_{\lambda,\mathrm{CO},0})
=
\operatorname{expit}(X_i^\top\theta_{\lambda,\mathrm{CO},0}),
\]
and
\[
\lambda_{\mathrm{CO},1}(X_i;\theta_{\lambda,\mathrm{CO},1})
=
\operatorname{expit}(X_i^\top\theta_{\lambda,\mathrm{CO},1}).
\]
The corresponding score equations are
\begin{align}
0
=
\sum_{i=1}^n
w_iX_i
\left[
\Delta_i\gamma_{iY_i}^{(m)}(\mathrm{NT})
-
\lambda_{\mathrm{NT}}(X_i;\theta_{\lambda,\mathrm{NT}})
\sum_{j=1}^{Y_i}
\gamma_{ij}^{(m)}(\mathrm{NT})
\right],
\label{eq:Mstep-lambda1}
\end{align}
\begin{align}
0
=
\sum_{i=1}^n
w_i(1-Z_i)X_i
\left[
\Delta_i\gamma_{iY_i}^{(m)}(\mathrm{CO})
-
\lambda_{\mathrm{CO},0}(X_i;\theta_{\lambda,\mathrm{CO},0})
\sum_{j=1}^{Y_i}
\gamma_{ij}^{(m)}(\mathrm{CO})
\right],
\label{eq:Mstep-lambda2}
\end{align}
and
\begin{align}
0
=
\sum_{i=1}^n
w_iZ_iX_i
\left[
\Delta_i\gamma_{iY_i}^{(m)}(\mathrm{CO})
-
\lambda_{\mathrm{CO},1}(X_i;\theta_{\lambda,\mathrm{CO},1})
\sum_{j=1}^{Y_i}
\gamma_{ij}^{(m)}(\mathrm{CO})
\right].
\label{eq:Mstep-lambda3}
\end{align}

An interesting special case is the treatment-arm complier hazard
$\lambda_{\mathrm{CO},1}$. Under strong monotonicity,
\[
Z_i\gamma_{ij}^{(m)}(\mathrm{CO})
=
I(Z_i=1,A_{ij}=1),
\]
because, among individuals assigned to treatment, the latent principal
stratum is observed whenever treatment uptake is observed. Therefore,
the update for $\lambda_{\mathrm{CO},1}$ does not depend on the posterior
probabilities from previous EM iterations.

In the real-data analyses, we impose the restriction that the
covariate slopes in the complier hazard models are the same under
$Z_i=0$ and $Z_i=1$, while allowing different intercepts. Let
\[
\widetilde X_i
=
(X_i^\top,Z_i)^\top
\]
and parameterize
\[
\lambda_{\mathrm{CO}}(Z_i,X_i;\widetilde{\theta}_{\lambda,\mathrm{CO}})
=
\operatorname{expit}
\left(
\widetilde X_i^\top\widetilde{\theta}_{\lambda,\mathrm{CO}}
\right),
\]
where the coefficient for $Z_i$ represents the difference between the
two treatment-specific intercepts. Then $\widetilde{\theta}_{\lambda,\mathrm{CO}}^{(m+1)}$
solves
\begin{align}
0
=
\sum_{i=1}^n
w_i\widetilde X_i
\left[
\Delta_i\gamma_{iY_i}^{(m)}(\mathrm{CO})
-
\lambda_{\mathrm{CO}}
(Z_i,X_i;\widetilde{\theta}_{\lambda,\mathrm{CO}})
\sum_{j=1}^{Y_i}
\gamma_{ij}^{(m)}(\mathrm{CO})
\right].
\label{eq:Mstep-lambda-constrained}
\end{align}

If the event hazards are allowed to vary across visits, let
\[
\lambda_{\mathrm{NT},j}(X_i;\theta_{\lambda,\mathrm{NT},j})
=
\operatorname{expit}(X_i^\top\theta_{\lambda,\mathrm{NT},j}),
\]
\[
\lambda_{\mathrm{CO},0,j}(X_i;\theta_{\lambda,\mathrm{CO},0,j})
=
\operatorname{expit}(X_i^\top\theta_{\lambda,\mathrm{CO},0,j}),
\]
and
\[
\lambda_{\mathrm{CO},1,j}(X_i;\theta_{\lambda,\mathrm{CO},1,j})
=
\operatorname{expit}(X_i^\top\theta_{\lambda,\mathrm{CO},1,j}).
\]
For a fixed visit $j$, only individuals satisfying $Y_i\ge j$ belong
to the risk set. The corresponding M-step score equations are
\[
\sum_{i:Y_i\ge j}
w_iX_i
\gamma_{ij}^{(m)}(\mathrm{NT})
\left\{
D_{ij}-\lambda_{\mathrm{NT},j}(X_i;\theta_{\lambda,\mathrm{NT},j})
\right\}
=0,
\]
\[
\sum_{i:Y_i\ge j}
w_i(1-Z_i)X_i
\gamma_{ij}^{(m)}(\mathrm{CO})
\left\{
D_{ij}-\lambda_{\mathrm{CO},0,j}(X_i;\theta_{\lambda,\mathrm{CO},0,j})
\right\}
=0,
\]
and
\[
\sum_{i:Y_i\ge j}
w_iZ_iX_i
\gamma_{ij}^{(m)}(\mathrm{CO})
\left\{
D_{ij}-\lambda_{\mathrm{CO},1,j}(X_i;\theta_{\lambda,\mathrm{CO},1,j})
\right\}
=0.
\]
Thus, each visit-specific event-hazard parameter can again be updated
by a weighted logistic regression, with weights determined by the
posterior probability of the corresponding latent state.

\section{A class of generalized ITT estimands}
\label{sec: Partial complier estimands}
For $k\in\{1,\ldots,K\}$ and $r\in\{0,\ldots,K\}$, define the partial complier, $\mathrm{PCO}_r=\{S_{1:r}=\mathrm{CO}_{1:r}\}$, with $\mathrm{PCO}_0$ the full population, and
\[
\mathrm{PCOATE}(k\mid r)=\frac{1-P(T(1)>k\mid \mathrm{PCO}_r)}{1-P(T(0)>k\mid \mathrm{PCO}_r)}.
\]
These are  contrasts in different latent subgroups. On $\mathrm{PCO}_r$, $A_k(1)=1$ for $k\le r$, while $A_k(1)$ is unrestricted (or set at its natural value) for $k>r$; hence for $k>r$, $\mathrm{PCOATE}(k\mid r)$
is not the effect of setting treatment to one throughout follow-up. The two special cases are $\mathrm{PCOATE}(k\mid0)=\mathrm{ITT}(k)$ and $\mathrm{PCOATE}(k\mid K)=\mathrm{ACOATE}(k)$.

Under Assumptions~\ref{assuumption: consistency}--\ref{assump:positivity}, the HMM components are identified. For $r\geq1$,
\[
P(\mathrm{PCO}_r\mid X=x)=p_{\mathrm{CO}}(x)\prod_{j=2}^r q_{\mathrm{CO},\mathrm{CO},j}(x).
\]
 For $k\leq r$,
\[
P(T(z)>k\mid \mathrm{PCO}_r,X=x)=\prod_{j=1}^{k}\{1-\lambda_{\mathrm{CO},z,j}(x)\}.
\]
For $k>r\geq1$, with $s_r=\mathrm{CO}$,
\[
P(T(z)>k\mid \mathrm{PCO}_r,X=x)=\left[\prod_{j=1}^{r}\{1-\lambda_{\mathrm{CO},z,j}(x)\}\right]
\sum_{s_{r+1:k}\in\mathcal S^{k-r}}\prod_{j=r+1}^{k}q_{s_{j-1},s_j,j}(x)\{1-\lambda_{s_j,z,j}(x)\}.
\]
Consequently,
\[
P(T(z)>k\mid \mathrm{PCO}_r)=\frac{\mathbbm E[P(T(z)>k\mid \mathrm{PCO}_r,X)P(\mathrm{PCO}_r\mid X)]}{\mathbbm E[P(\mathrm{PCO}_r\mid X)]}.
\]
The stratum proportion $P(\mathrm{PCO}_r)$ should be reported with the corresponding effect estimate. The case $r=0$ uses the marginal formula below:
\begin{align*}
P(T(z)>k)=\mathbbm E\left[\sum_{s_{1:k}\in\mathcal S^k}p_{s_1}(X)\prod_{j=2}^{k}q_{s_{j-1},s_j,j}(X)\prod_{j=1}^{k}\{1-\lambda_{s_j,z,j}(X)\}\right].
\end{align*}

\begin{figure}
    \centering
    \includegraphics[width=1\linewidth]{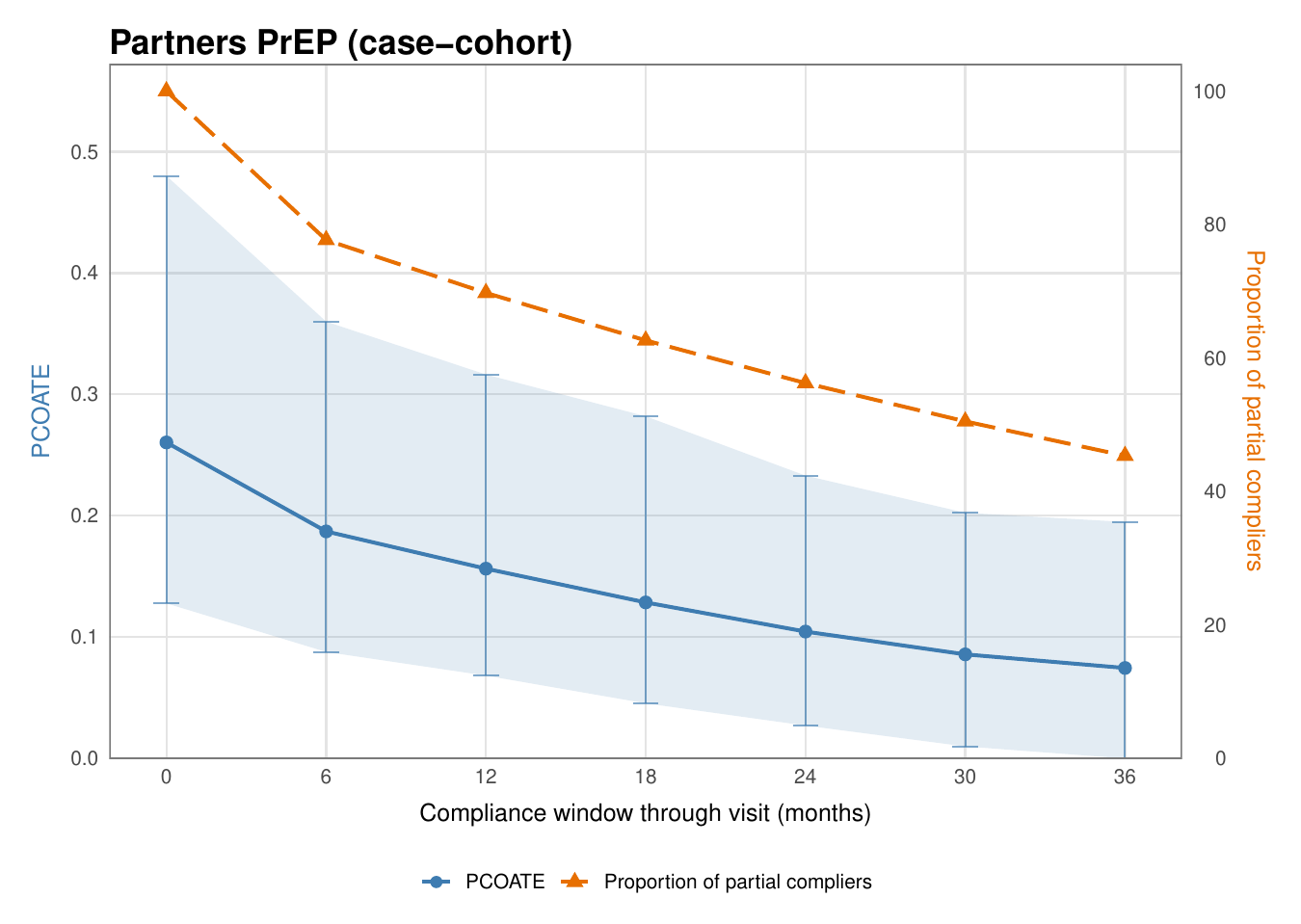}
    \caption{Estimated PCOATE and the proportion of partial compliers in the Partners PrEP case–cohort analysis without covariate adjustment. The blue curve shows estimates across compliance windows, with 95\% percentile bootstrap confidence intervals based on 250 replicates; the estimate at the full 36-month compliance window corresponds to ACOATE. The orange dashed curve shows the estimated proportion of partial compliers (right axis). The outcome horizon is fixed at 36 months.}
    \label{fig:PCOATE 1}
\end{figure}

\begin{figure}
    \centering
    \includegraphics[width=1\linewidth]{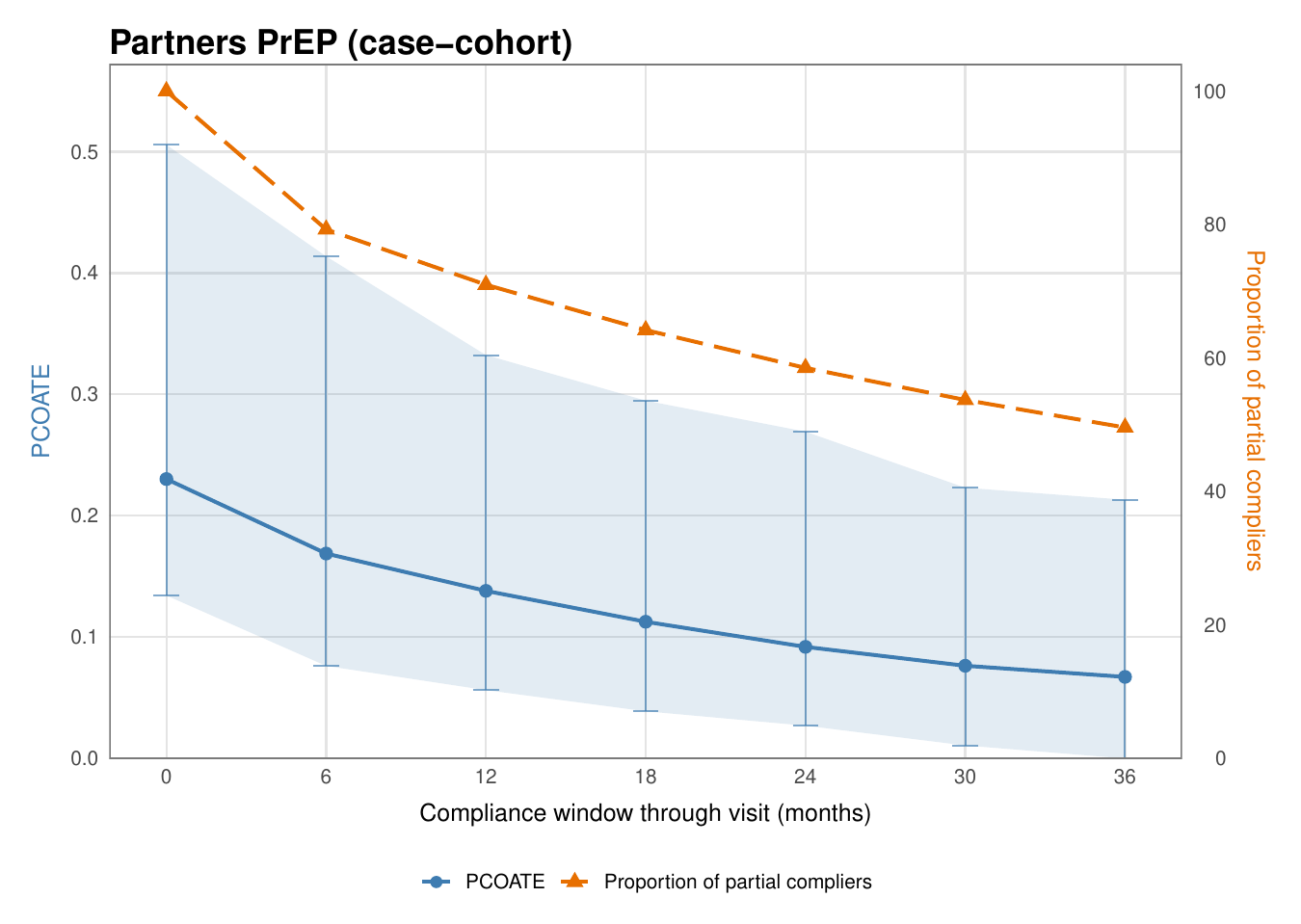}
    \caption{Estimated PCOATE and the proportion of partial compliers in the Partners PrEP case–cohort analysis with covariate adjustment. The blue curve shows estimates across compliance windows, with 95\% percentile bootstrap confidence intervals based on 250 replicates; the estimate at the full 36-month compliance window corresponds to ACOATE. The orange dashed curve shows the estimated proportion of partial compliers (right axis). The outcome horizon is fixed at 36 months.}
    \label{fig:PCOATE 2}
\end{figure}

\begin{figure}
    \centering
    \includegraphics[width=1\linewidth]{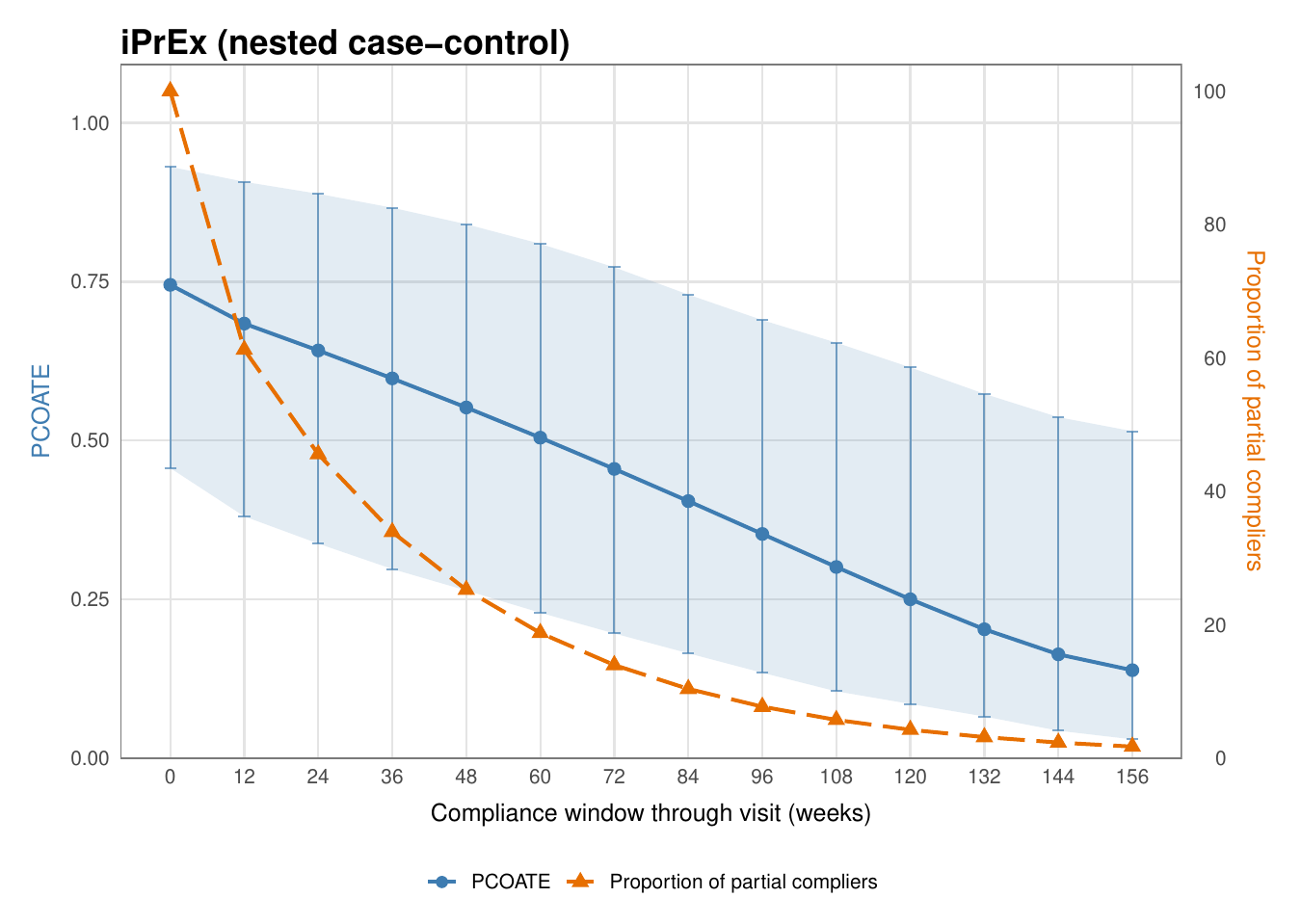}
    \caption{Estimated PCOATE and the proportion of partial compliers in the iPrEx nested case–control analysis without covariate adjustment. The blue curve shows estimates across compliance windows, with 95\% percentile bootstrap confidence intervals based on 250 replicates; the estimate at the full 156-week compliance window corresponds to ACOATE. The orange dashed curve shows the estimated proportion of partial compliers (right axis). The outcome horizon is fixed at 156 weeks.}
    \label{fig:PCOATE 3}
\end{figure}

\begin{figure}
    \centering
    \includegraphics[width=1\linewidth]{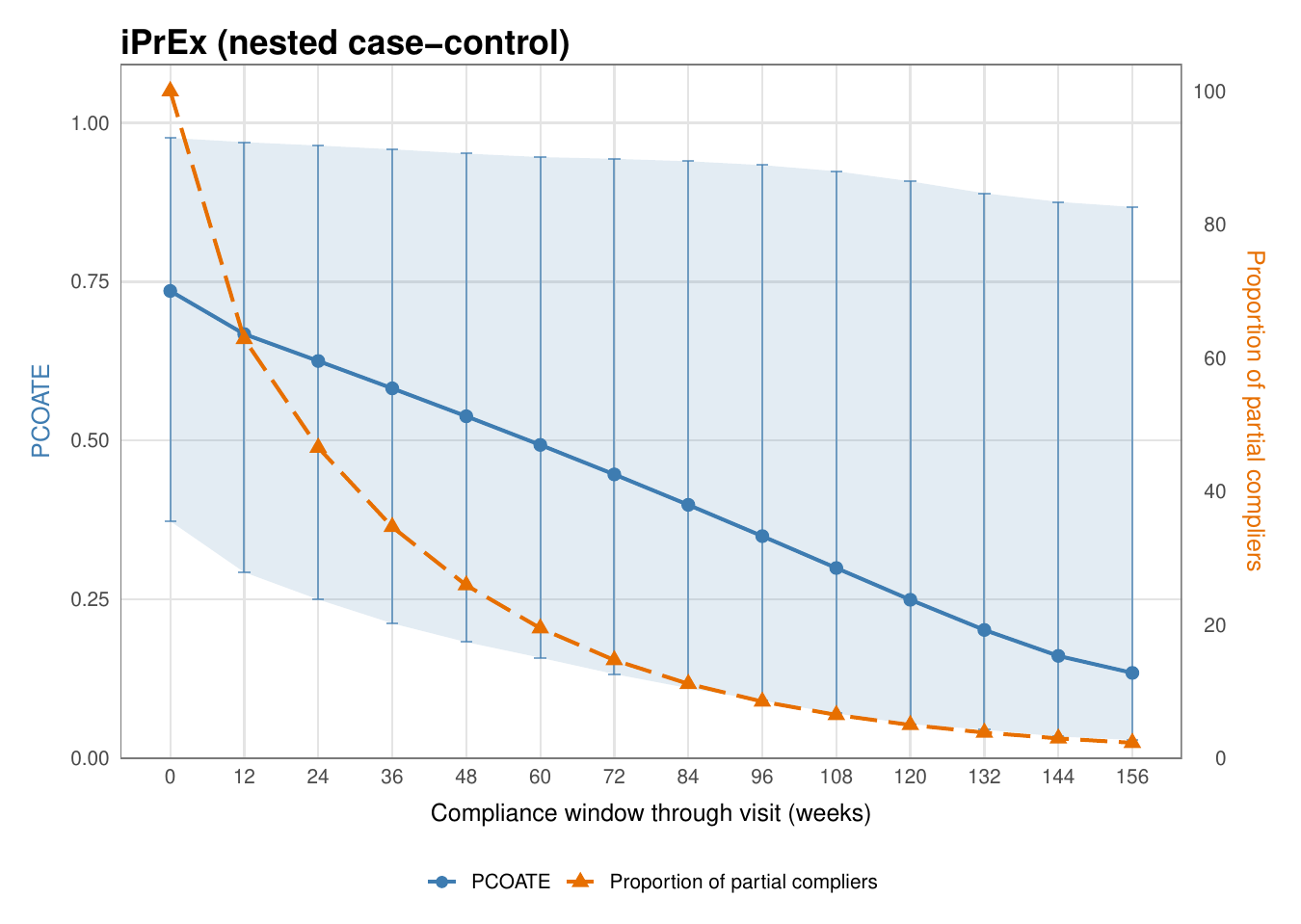}
    \caption{Estimated PCOATE and the proportion of partial compliers in the iPrEx nested case–control analysis with covariate adjustment. The blue curve shows estimates across compliance windows, with 95\% percentile bootstrap confidence intervals based on 250 replicates; the estimate at the full 156-week compliance window corresponds to ACOATE. The orange dashed curve shows the estimated proportion of partial compliers (right axis). The outcome horizon is fixed at 156 weeks.}
    \label{fig:PCOATE 4}
\end{figure}

\section{Additional real data analysis results}

In Table \ref{tab:covariate_profiles}, we show the covariate profiles for the two empirical studies. From Figure \ref{fig:PCOATE 1} to \ref{fig:PCOATE 4}, we show the estimates for PCOATE and the corresponding estimated proportions of partial always-compliers.
% Preamble:
% \usepackage{booktabs}
% \usepackage{threeparttable}

\begin{table}[htbp]
\centering
\begin{threeparttable}
\caption{Covariate profiles in the full analysis cohorts and
among always-compliers (ACO).}
\label{tab:covariate_profiles}

\begin{tabular}{@{}lrr@{}}
\toprule
Covariate & Full cohort & ACO \\
\midrule
\multicolumn{3}{@{}l}{\textbf{Partners PrEP (case-cohort)}} \\
\addlinespace[0.3em]
Male, proportion                     & 0.622 & 0.738 \\
Age, years                           & 34.58 & 37.87 \\
Number of sex acts                   & 5.962 & 5.419 \\

\addlinespace[0.8em]
\multicolumn{3}{@{}l}{\textbf{iPrEx (nested case-control)}} \\
\addlinespace[0.3em]
Number of partners $\leq 5$, proportion & 0.437 & 0.253 \\
Post-secondary education, proportion   & 0.428 & 0.434 \\
Age, years                             & 27.14 & 35.39 \\
\bottomrule
\end{tabular}

\begin{tablenotes}[flushleft]
\footnotesize
\item Values are means for continuous variables and proportions
for binary variables. ACO denotes always-compliers.
Post-secondary education is contrasted with secondary education
or less.
\end{tablenotes}
\end{threeparttable}
\end{table}
\end{document}